\documentclass[a4paper,USenglish,cleveref, autoref]{lipics-v2021} 

\usepackage[T1]{fontenc}
\usepackage{cite}
\usepackage{amsmath,amssymb,amsfonts}
\usepackage{mathtools}
\usepackage{algorithmic}
\usepackage{graphicx}
\usepackage{textcomp}
\usepackage{url}
\usepackage{tikz}
\usepackage{subcaption}
\usepackage{nicefrac}
\usepackage{framed}
\usepackage{tabularx}

\DeclareMathOperator{\dist}{dist}
\DeclareMathOperator{\indeg}{deg^{--}}
\DeclareMathOperator{\outdeg}{deg^{+}}

\usetikzlibrary{calc,shapes}

\newlength{\RoundedBoxWidth}
\newsavebox{\GrayRoundedBox}
\newenvironment{GrayBox}[1]%
   {\setlength{\RoundedBoxWidth}{.93\textwidth}
    \def\boxheading{#1}
    \begin{lrbox}{\GrayRoundedBox}
       \begin{minipage}{\RoundedBoxWidth}}%
   {   \end{minipage}
    \end{lrbox}
    \begin{center}
    \begin{tikzpicture}%
       \node(Text)[draw=black!20,fill=white,rounded corners,%
             inner sep=2ex,text width=\RoundedBoxWidth]%
             {\usebox{\GrayRoundedBox}};
        \coordinate(x) at (current bounding box.north west);
        \node [draw=white,rectangle,inner sep=3pt,anchor=north west,fill=white] 
        at ($(x)+(6pt,.75em)$) {\boxheading};
    \end{tikzpicture}
    \end{center}}

\newenvironment{defproblemx}[2][]{\noindent\ignorespaces%
    \FrameSep=6pt%
    \parindent=0pt%
    \vspace*{-1.5em}
    \begin{GrayBox}{#2}
    \begin{tabular*}{\textwidth}{@{\hspace{.1em}} >{\itshape} p{1.2cm} p{0.87\textwidth} @{}}%
}{
    \end{tabular*}%
    \end{GrayBox}%
    \ignorespacesafterend
}

\newcommand{\defproblem}[3]{
  \begin{defproblemx}{#1}
    Input:  & #2 \\
    Question: & #3
  \end{defproblemx}
}

\title{Computing the Demand-Aware Network Throughput is NP-hard}

\author{Bruno Maria René Gonzalez}{Technische Universität Berlin, Germany}{b.gonzalez.1@campus.tu-berlin.de}{}{}
\author{Sami Kharma}{Zuse Institut Berlin, Germany}{kharma@zib.de}{0000-0003-0963-3771}{Supported by the German Research Foundation (DFG, grant 414984028: CRC 1404 -- FONDA).}
\author{Matthias Bentert}{Technische Universität Berlin, Germany}{bentert@tu-berlin.de}{0009-0009-0705-972X}{Supported by the German Research Foundation (DFG, grant 1-5003036: SPP 2378 -- ReNO-2).}
\author{Florian Schintke}{Zuse Institut Berlin, Germany}{schintke@zib.de}{0000-0003-4548-788X}{}
\author{Stefan Schmid}{Technische Universität Berlin, Germany}{stefan.schmid@tu-berlin.de}{}{}

\authorrunning{B. M. R. Goanzalez, S. Kharma, M. Bentert, F. Schintke, and S. Schmid}

\Copyright{Bruno Maria René Goanzalez, Sami Kharma, Matthias Bentert, Florian Schintke, and Stefan Schmid}



\nolinenumbers 

\EventEditors{John Q. Open and Joan R. Access}
\EventNoEds{2}
\EventLongTitle{42nd Conference on Very Important Topics (CVIT 2016)}
\EventShortTitle{CVIT 2016}
\EventAcronym{CVIT}
\EventYear{2016}
\EventDate{December 24--27, 2016}
\EventLocation{Little Whinging, United Kingdom}
\EventLogo{}
\SeriesVolume{42}
\ArticleNo{23}

\begin{document}

\maketitle

\begin{abstract}
    The throughput of a network for a given demand matrix is the largest factor by which all demands can be scaled while still allowing the network to serve them.
    We consider a setting that was recently introduced by Bentert, Avin, and Schmid (PODC~'26), where the network topology can be chosen in a demand-aware manner, depending on the matrix, subject to a fixed capacity budget at every node.
    They considered doubly stochastic demand matrices and  
    provided a separation result between optimal demand-oblivious and demand-aware network throughput; however, the question whether the optimal demand-aware throughput can be computed efficiently was left as an open problem.
    
    Our first result answers this question in the negative: we show that it is NP-hard to compute the optimal throughput for doubly stochastic demand matrices.
    We then allow nodes to have different total demands and consider 
    doubly \emph{sub}stochastic matrices.
    Here, we show that even deciding whether all demands can be served (that is, the throughput is~$1$) is NP-hard when every row and column contains at most three non-zero entries.
    Thus, the problem remains computationally hard even for the practically relevant case of sparse demand matrices.
\end{abstract}

\clearpage

\section{Introduction}

The performance of distributed machine learning applications running on thousands of accelerators increasingly depends on efficient communication. For example, AllReduce and All-to-All collective communication operations can become major bottlenecks, and can contribute up to 30\% of end-to-end latency in tensor-parallel workloads~\cite{Subramanian2026RCCLX}.

Accordingly, over the last years, significant research effort has gone into the design of high-throughput communication networks. 
The communication demands for the network can be described by a matrix, where an entry specifies how much data one node wants to send to another.
The throughput of a network with respect to this matrix is the largest factor by which all demands can be scaled without violating the link capacities.
There are generally two settings considered in the literature:
\begin{itemize}
    \item In the demand-oblivious setting, the network topology must be chosen first and is optimized for the worst-case demands.
    \item In the demand-aware setting, the demand matrix is known and the network topology can be chosen afterwards.
\end{itemize}

Intuitively, these notions of demand-oblivious and demand-aware networks are related to similar notions in the context of data structures. For example, a classic balanced binary search tree is oblivious to its access pattern and typically designed to provide a logarithmic access cost for arbitrary request sequences. Demand-aware binary search trees, such as biased binary search trees~\cite{bent1985biased} or self-adjusting splay trees~\cite{sleator1985self}, are optimized toward the workload they serve; they can achieve an access cost proportional to the entropy of the request distribution. 
In contrast to balanced binary search trees, where lookup operations start at the root and target a specific key, \emph{communication requests} can occur between two arbitrary nodes (the communication partners) in the context of network throughput.

The demand-oblivious network throughput has already been studied intensively ~\cite{jain2014maximizing,jyothi2016measuring,yuan2014lfti,zerwas2023duo,griner2021cerberus,addanki2025vermilion,addanki2023mars,KCKL05} and it is known that the optimal worst-case throughput of demand-oblivious networks connecting $n$ nodes is~$\frac{n}{2n-1} \approx \frac{1}{2}$~\cite{KCKL05}.
While empirical studies suggest that demand-aware networks can achieve a higher throughput~\cite{griner2021cerberus,addanki2025vermilion,addanki2023mars,farrington2013multiport}, 
these results long lacked theoretical underpinnings. Rather, researchers focused on the related problem of optimizing communication networks to provide \emph{short paths} between frequently communicating nodes~\cite{avin2020demand,avin2022demand,avin2019toward}. It has been shown that similarly to data structures like balanced binary search trees, the average path length of a communication request can be reduced from logarithmic (in the demand-oblivious network) to the entropy of the demand matrix (in the demand-aware network)~\cite{avin2020demand}, hence establishing a separation between demand-oblivious and demand-aware networks. 

The problem of optimizing demand-aware network throughput is also of practical relevance in the context of reconfigurable optical datacenter networks. In particular, Vermilion~\cite{addanki2025vermilion} exploits the relationship between periodic optical switching schedules and the static topologies they emulate to achieve provably high throughput. While Vermilion provides a polynomial-time construction with formal throughput guarantees, computing throughput-optimal emulated topologies under degree constraints was observed to be computationally challenging. This further motivates the study of the computational complexity of demand-aware throughput optimization.

Only recently, such a separation between optimal demand-oblivious and demand-aware networks has also been established for the throughput: Bentert, Avin, and Schmid in their PODC~'26 paper~\cite{BAS26} showed that the demand-aware throughput asymptotically approaches at least $\frac{5}{8}$. However, their result is non-constructive and based on the probabilistic method. Moreover, the question whether the optimal demand-aware throughput can be computed efficiently was open.
Our first main contribution in this paper resolves this question in the negative by showing NP-hardness.

Bentert et al.'s model assumes doubly stochastic demand matrices.
This means that every node sends and receives the same total amount of data.
This assumption can be made without loss of generality in the demand-oblivious case and Bentert et al.~transferred the same assumption to the demand-aware case.
However, we show that the assumption makes a difference in the demand-aware case.
In particular, for doubly stochastic input matrices, the question whether throughput~$1$ is achievable is trivial.
It is possible if and only if each demand can be served via direct arcs, that is, if each demand is a multiple of~$\nicefrac{1}{(2n-1)}$.
We also consider the setting where the input matrix is \emph{not} necessarily doubly stochastic, that is, we allow doubly \emph{sub}stochastic demand matrices.
By scaling the demand matrix, it can be reduced to an equivalent instance with a doubly substochastic demand matrix, so this assumption is without loss of generality.
Our second main result shows that checking whether throughput one is possible in very sparse doubly substochastic settings is also NP-hard.
This setting is also motivated by the fact that real-world datacenter workloads typically produce sparse demand matrices~\cite{KSGPC09,BMCMMS12}.

\section{Preliminaries}

We follow the notation of Bentert, Avin, and Schmid~\cite{BAS26}.
In particular, for a positive integer~$n$, we use~$[n]$ to denote the set~$\{1,2,\ldots,n\}$ and we use~$\boldsymbol{1}_x$ for a Boolean expression~$x$ to denote~$1$ if~$x$ holds and~$0$ otherwise.
A network is a directed multigraph, that is, it can contain self-loops and parallel arcs.
Occasionally, we also consider directed simple graphs.
These have neither self-loops nor parallel arcs, but may contain both arcs~\((u,v)\) and~\((v,u)\) for a pair~$u,v$ of vertices.
We denote the in-degree of a vertex~$v$ in a directed graph~$G$ by~$\indeg_G(v)$ and the out-degree by~$\outdeg_G(v)$.
If each vertex in a directed graph~$G$ has exactly~$r$ incoming and outgoing arcs, then~$G$ is a \emph{directed~$r$-regular graph}.
We also say that~$G$ is a regular directed graph if it is a directed~$r$-regular graph for some value~$r$.
A path~$P$ in a directed graph~$G=(V,A)$ is a sequence of distinct vertices~$(v_0,v_1,\ldots,v_\ell)$ such that~$(v_{i-1},v_i) \in A$ for each~$i \in [\ell]$.
We say that~$P$ is a path from~$v_0$ to~$v_\ell$ or a~$v_0$-$v_\ell$-path.
We also sometimes denote a path by its sequence of arcs~$((v_0,v_1),(v_1,v_2),\ldots,(v_{\ell-1},v_\ell))$.
The \emph{length} of~$P$ is the number of arcs in it, that is,  the length is~$\ell$.
A path in an undirected graph is defined analogously, with~$(v_{i-1},v_i)$ replaced by~$\{v_{i-1},v_i\}$ and arcs replaced by edges.
The distance~$\dist_G(u,v)$ is the length of a shortest~$u$-$v$-path in~$G$ or~$\infty$ if no such path exists.
Each vertex has distance~$0$ to itself, that is,~$\dist_G(v,v) = 0$ for all vertices~$v$.
However, like Bentert, Avin, and Schmid, we still require demand from a node~$v$ to itself to be routed through at least one arc (possibly a self-loop).
A cycle in an undirected graph is a path~$P=(v_0,v_1,v_2,\ldots,v_\ell)$ with the additional edge~$\{v_0,v_\ell\}$.
The length of such a cycle is the number~$\ell+1$ of edges in it.
A triangle is a cycle of length~$3$.

A matrix is \emph{doubly stochastic} if each entry is non-negative and each row and each column sums to exactly~$1$.
It is a doubly \emph{substochastic} matrix if each entry is non-negative and each row and column sums to at most~$1$.
For a matrix~$\mathcal{M} = (a_{i,j})_{i,j \in [n]}$ and a number~$x$, we use the shorthand~$x \mathcal{M} = (x a_{i,j})_{i,j \in [n]}$.
Given a matrix~${\mathcal{M} = (a_{i,j})_{i,j \in [n]}}$ and a directed graph~$G$ with arc capacities and vertex set~$[n]$, we say that~$G$ can \emph{host}~$\mathcal{M}$ if there is a flow (a collection~${\mathcal{P} = \{(P_1,d_1),(P_2,d_2),\ldots,(P_{\ell},d_{\ell})\}}$ of $\ell$ pairs---where each~$P_i$ is a directed (non-empty) path or cycle in~$G$ from some vertex~$s_i$ to some (not necessarily different) vertex~$t_i$ and~$d_i \geq 0$) such that~$\mathcal{P}$ is a multi-commodity flow in~$G$ satisfying the demand requirements of~$\mathcal{M}$ and not violating the capacities of~$G$.
If the graph is~$r$-regular and each arc has capacity~$\frac{1}{r}$, then this is equivalent to setting each capacity to~$1$ and requiring that~$G$ can satisfy the multi-commodity flow described by~$r \mathcal{M}$.
More formally, it holds that
\begin{itemize}
    \item for all~$(u,v) \in V \times V$, $\sum_{i \in [\ell]} (d_i \cdot \boldsymbol{1}_{s_i=u} \cdot \boldsymbol{1}_{t_i=v}) = r \cdot a_{u,v}$, and
    \item for all arcs~$e = (u,v)$ in~$G$, it holds that $\sum_{i \in [\ell]} (d_i \cdot \boldsymbol{1}_{e \in A_i}) \leq 1$, where~$A_i$ is the set of arcs in~$P_i$.
\end{itemize}
The \emph{throughput} of~$G$ with respect to~$\mathcal{M}$ is the largest number~$\theta$ such that~$G$ can host the matrix~$\theta \mathcal{M}$.
The main algorithmic question we investigate is therefore the following.

\defproblem{\textsc{Demand-Aware Throughput}}{A doubly substochastic~$n \times n$ demand matrix~$\mathcal{M}$ and a number~$0 \leq \kappa \leq 1$.}{Is there a directed $(2n-1)$-regular graph~$G=([n],A)$, where each arc has capacity~$\nicefrac{1}{(2n-1)}$ such that the throughput of~$G$ with respect to~$\mathcal{M}$ is at least~$\kappa$?}

Note that the sum of capacities leaving and entering each vertex in~$G$ is exactly one and a self-loop contributes once to each of the two sums.
We mention in passing that Bentert, Avin, and Schmid~\cite{BAS26} defined the same problem with doubly stochastic input matrices.
As argued in the introduction, we believe the case of doubly substochastic matrices to be worth investigating.
Throughout the paper, we assume that the input matrix~$\mathcal{M}$ contains at least one non-zero entry as otherwise the throughput is~$\infty$.

\section{NP-hardness for Doubly Stochastic Matrices}
\label{sec:doubly}
In this section, we resolve the open problem posed by Bentert et al.~\cite{BAS26}, that is, we show that \textsc{Demand-Aware Throughput} remains NP-hard even if the input matrix is doubly stochastic.
We proceed in four main steps.
First, we show that a problem we call \textsc{Multiset Triangle Coloring} is NP-hard.
The formal problem definition of this and the next problem can be found in \cref{sec:triangle,sec:diamond}, respectively.
Second, we use the previous hardness to show that \textsc{Red-Blue Diamond Flow Partition} is NP-hard.
Third, we show that \textsc{Red-Blue Diamond Flow Partition} remains NP-hard even if the input graph is a simple regular directed graph.
We do this via a reduction from the problem to itself.
Lastly, we reduce \textsc{Red-Blue Diamond Flow Partition} on regular directed graphs to \textsc{Demand-Aware Throughput}, where the demand matrix is doubly stochastic.

\subsection{Multiset Triangle Coloring}
\label{sec:triangle}
We first show that \textsc{Multiset Triangle Coloring} is NP-hard.
The problem is formally defined as follows.

\defproblem{\textsc{Multiset Triangle Coloring}}{An undirected simple graph~$G=(V,E)$, a proper 3-coloring\footnotemark{} function~$\phi \colon V \rightarrow [3]$, and a multiset~$\mathcal{F}$ of triangles in~$G$ such that each edge in~$E$ appears in exactly three triangles\footnotemark{}.}{Can the triangles in~$\mathcal{F}$ be colored by~$[3]$ such that for each edge~$e \in E$, the three triangles containing~$e$ receive different colors?}
To show hardness of this problem, we reduce from \textsc{3-Coloring}, which is known to be NP-hard~\cite{Stockmeyer73}.
Therein, one is given an undirected graph~$G$ and is asked whether the vertices of~$G$ can be colored with three colors such that no edge has two endpoints with the same color.
\footnotetext[1]{A function~$\phi$ is a proper $3$-coloring for a graph~$G=(V,E)$ if it assigns each vertex in~$V$ a number in~$[3]$ such that~$\phi(u) \neq \phi(v)$ for all~$\{u,v\} \in E$.}
\footnotetext{If two triangles contain the same set of vertices and edges, we still consider them distinct triangles in~$\mathcal{F}$. In particular, they both contribute to the number of times an edge is contained in a triangle and they must receive distinct colors in a solution.}

\begin{proposition}
    \label{prop:triangle}
    \textsc{Multiset Triangle Coloring} is NP-hard. This hardness holds even if the input graph does not contain any isolated vertices.
\end{proposition}

\begin{proof}
    We reduce from \textsc{3-Coloring}, which is known to be NP-hard~\cite{Stockmeyer73}.
    Let~$G=(V,E)$ be an instance of \textsc{3-Coloring}.
    We assume without loss of generality that~$G$ contains at least one edge and does not contain any isolated vertices, that is, vertices without any incident edges.
    We construct an equivalent instance~$(H,\phi,\mathcal{F})$ in two stages.
    First, we create an intermediate graph~$G'=(V',E')$ from~$G$ by adding a new vertex~$x_e$ for each edge~$e=\{u,v\}$ in~$E$ and the edges~$\{u,x_e\}$ and~$\{v,x_e\}$.
    See \cref{fig:G'} for an illustration.
    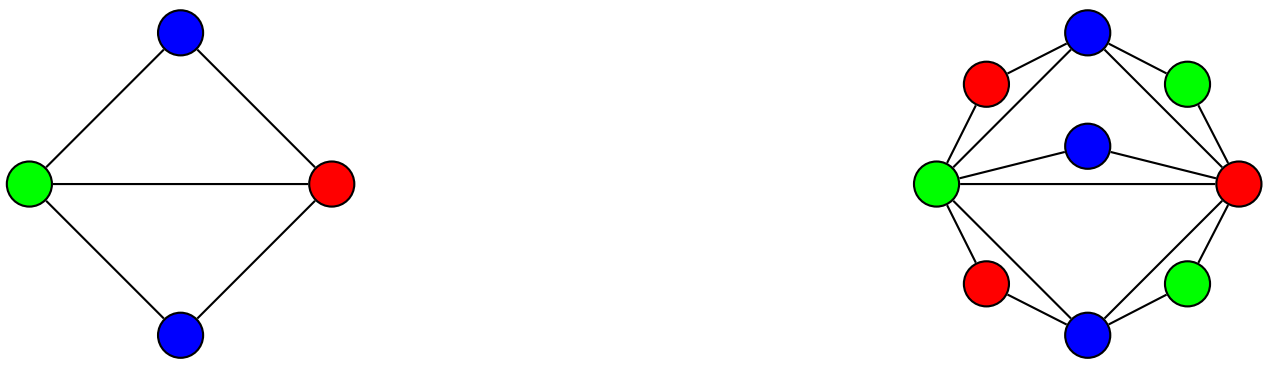
\begin{figure}
        \centering
        \begin{tikzpicture}
            \node[circle,draw,fill=green,inner sep=3pt] (u) at (0,0) {};
            \node[circle,draw,fill=red,inner sep=3pt] (v) at (2,0) {} edge (u);
            \node[circle,draw,fill=blue,inner sep=3pt] at (1,1) {} edge (u) edge(v);
            \node[circle,draw,fill=blue,inner sep=3pt] at (1,-1) {} edge(u) edge(v);
            
            \node[circle,draw,fill=green,inner sep=3pt] (U) at (6,0) {};
            \node[circle,draw,fill=red,inner sep=3pt] (V) at (8,0) {} edge (U);
            \node[circle,draw,fill=blue,inner sep=3pt] (W) at (7,1) {} edge (U) edge(V);
            \node[circle,draw,fill=blue,inner sep=3pt] (X) at (7,-1) {} edge(U) edge(V);
            \node[circle,draw,fill=red,inner sep=3pt] at (6.33,.66) {} edge(U) edge(W);
            \node[circle,draw,fill=red,inner sep=3pt] at (6.33,-.66) {} edge(U) edge(X);
            \node[circle,draw,fill=blue,inner sep=3pt] at (7,.25) {} edge(U) edge(V);
            \node[circle,draw,fill=green,inner sep=3pt] at (7.66,.66) {} edge(W) edge(V);
            \node[circle,draw,fill=green,inner sep=3pt] at (7.66,-.66) {} edge(X) edge(V);
        \end{tikzpicture}
        \caption{An input graph~$G$ (left) and its corresponding intermediate graph~$G'$ (right) in the proof of \cref{prop:triangle}.}
        \label{fig:G'}
    \end{figure}
    If~$G$ is 3-colorable by a function~$\psi$, then we can extend this coloring to~$G'$ by assigning~$x_e$ the color in~$[3] \setminus \{\psi(u),\psi(v)\}$.
    Thus, $G'$ is 3-colorable if and only if~$G$ is.
    For notational convenience, we also define canonical triangles in~$G'$.
    A canonical triangle is a triangle that consists of~$u,v$, and~$x_e$ for each edge~$e = \{u,v\} \in E$.
    Note that each newly created vertex~$x_e$ is part of exactly one canonical triangle, and for each vertex~$v \in V$ it holds that~$v$ is in exactly as many canonical triangles in~$G'$ as the degree of~$v$ in~$G$.
    For each~$u \in V'$, let~$\ell_u$ be the number of canonical triangles that contain~$u$ and let~$T_u = \{t^u_0,\ldots,t^u_{\ell_u-1}\}$ be the set of canonical triangles containing~$u$.
    
    We next build~$H$ from~$G'$.
    To this end, we start with a vertex~$b_v$ for each~$v \in V'$ and a global vertex~$a$.
    Next, for each canonical triangle~$t=\{u,v,x_e\}$, we add two vertices~$p_t$ and~$q_t$.
    We also add a cycle~$(w^v_0,w^v_1,\ldots,w^v_{4\ell_v-1})$ of length~$4\ell_v$ for each~$v \in V'$, where~$w^v_{4i} = p_{t^v_i}$ and~$w^v_{4i+1} = q_{t^v_i}$ for all~$i \in \{0,1,\ldots,\ell_v-1\}$ and the remaining vertices are newly introduced.
    We make all vertices in the constructed cycle adjacent to both~$b_v$ and~$a$.
    See \cref{fig:H} for an example.
    \begin{figure}
        \centering
        \begin{tikzpicture}[wcycle/.style={line width=4.5pt,line cap=round,line join=round,opacity=.45}]
            \fill[orange,opacity=.45] (0,0) circle (7pt);
            \fill[violet,opacity=.45] (2,0) circle (7pt);
            \fill[teal,opacity=.45] (1,1) circle (7pt);
            
            \node[circle,draw,fill=green,inner sep=3pt,label=$u$] (u) at (0,0) {};
            \node[circle,draw,fill=red,inner sep=3pt,label=$v$] (v) at (2,0) {} edge (u);
            \node[circle,draw,fill=blue,inner sep=3pt,label=$x_e$] at (1,1) {} edge (u) edge(v);

            \draw[wcycle,orange] (6,0) -- (4,2) -- (6,2) -- (8,0)   (6,0.17) -- (8,0.17);
            \draw[wcycle,violet] (6,0) -- (8,2) -- (10,2) -- (8,0)  (6,0) -- (8,0);
            \draw[wcycle,teal]   (6,0) -- (6,-2) -- (8,-2) -- (8,0) (6,-0.17) -- (8,-0.17);
            
            \node[circle,draw,fill=green,inner sep=3pt,label=left:$p_t$] (p) at (6,0) {};
            \node[circle,draw,fill=red,inner sep=3pt,label=right:$q_t$] (q) at (8,0) {} edge (p);
            \node[circle,draw,fill=red,inner sep=3pt,label=left:$w^{x_e}_3$] (e1) at (6,-2) {} edge (p);
            \node[circle,draw,fill=green,inner sep=3pt,label=right:$w^{x_e}_2$] (e2) at (8,-2) {} edge(q) edge(e1);
            \node[circle,draw,fill=blue,inner sep=3pt,label=$b_{x_e}$] at (7,-1) {} edge(p) edge(q) edge(e1) edge(e2);
            \node[circle,draw,fill=red,inner sep=3pt,label=left:$w^{u}_3$] (u1) at (4,2) {} edge (p);
            \node[circle,draw,fill=green,inner sep=3pt,label=$w^{u}_2$] (u2) at (6,2) {} edge(q) edge(u1);
            \node[circle,draw,fill=blue,inner sep=3pt,label=left:$b_{u}$] at (6,1) {} edge(p) edge(q) edge(u1) edge(u2);
            \node[circle,draw,fill=red,inner sep=3pt,label=$w^{v}_3$] (v1) at (8,2) {} edge (p);
            \node[circle,draw,fill=green,inner sep=3pt,label=right:$w^{v}_2$] (v2) at (10,2) {} edge(q) edge(v1);
            \node[circle,draw,fill=blue,inner sep=3pt,label=right:$b_{v}$] at (8,1) {} edge(p) edge(q) edge(v1) edge(v2);
            \node[circle,draw,fill=blue,inner sep=3pt,label=$a$] at(7,3) {} edge(p) edge(q) edge(e1) edge(e2) edge(u1) edge(u2) edge(v1) edge(v2);
        \end{tikzpicture}
        \caption{The graph~$G'$ for the case where~$G$ only contains a single edge (left) and the corresponding graph~$H$ (right) in the proof of~\cref{prop:triangle}. The three $w$-cycles $\left(p_t,w^y_3,w^y_2,q_t\right)$ with $y\in\{u,v,x_e\}$ are highlighted in the color corresponding to the halo-color of the original vertex in $G'$. All $w$-cycles share the edge~$\{p_t,q_t\}$.}
        \label{fig:H}
    \end{figure}
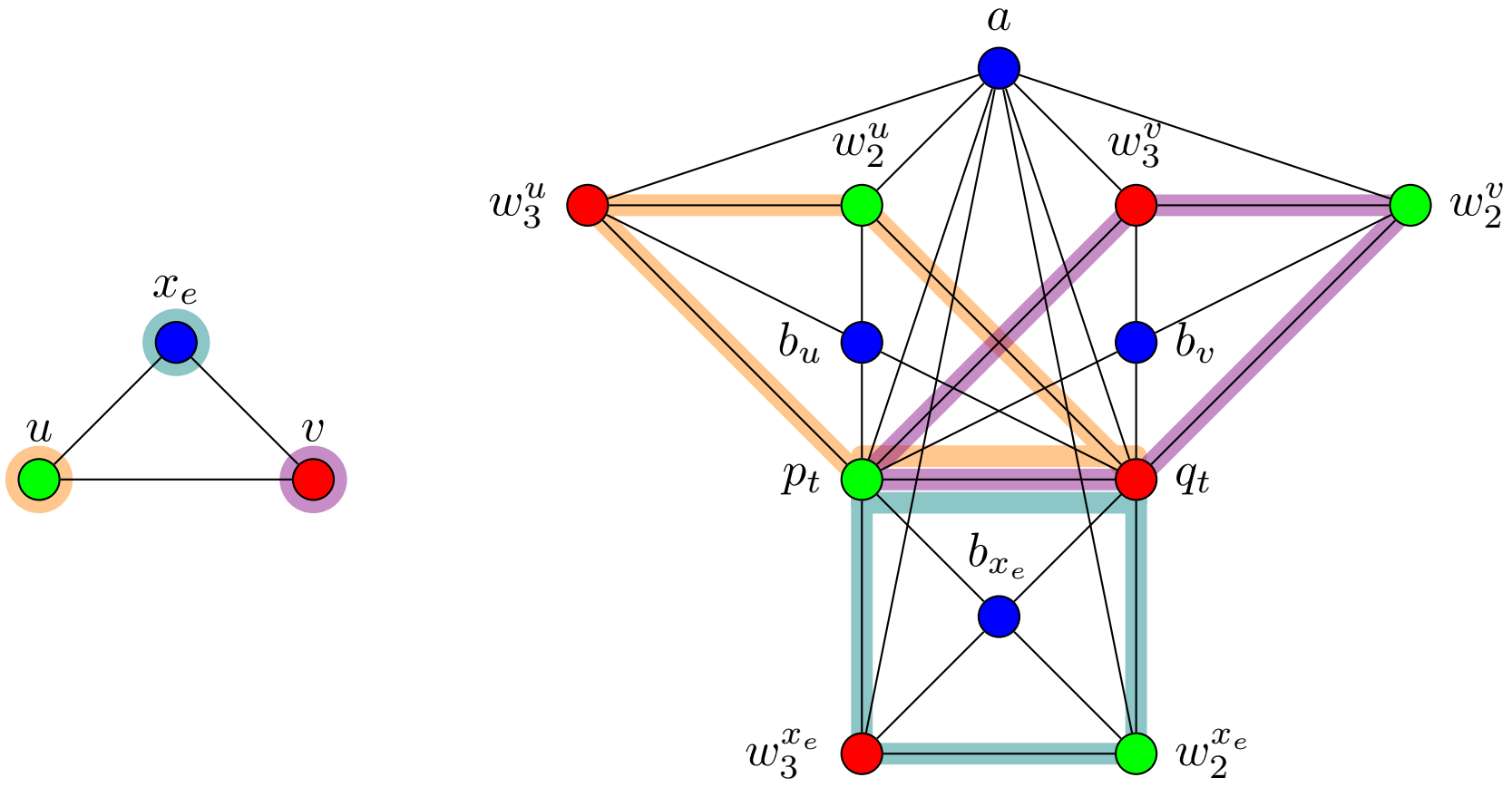
    This concludes the construction of~$H$.
    Note that~$H$ does not contain any isolated vertices.
    In the following, we will take all subscript indices of~$w^v$-vertices modulo~$4\ell_v$ for notational convenience.
    
    We next define the 3-coloring for~$H$.
    We assign~$\phi(a) = 3$ and~$\phi(b_u) = 3$ for each~$u \in V'$.
    We assign~$\phi(w^v_i) = 1$ for all~$v \in V'$ if~$i$ is odd and~$\phi(w^v_i) = 2$ otherwise.
    Note that all vertices~$p_t$ are assigned color~$2$ and all vertices~$q_t$ are assigned color~$1$ in this way.
    Moreover, no edge in~$H$ has two endpoints of the same color by construction.

    Finally, we define~$\mathcal{F}$.
    For each~$v \in V'$ and each~$i \in \{0,1,\ldots,4\ell_v-1\}$, we add the triangle~$\{a,w^v_i,w^v_{i+1}\}$ once if~$i$ is odd.
    If~$i$ is divisible by~$4$, that is, $w^v_{i}=p_t$ and~$w^v_{i+1} = q_t$ for some canonical triangle~$t$, then we do not add the triangle.
    In the remaining case in which $i$ is even yet not divisible by~$4$, we add the triangle~$\{a,w^v_{i},w^v_{i+1}\}$ twice to~$\mathcal{F}$.
    We also add the triangle~$\{b_v,w^v_{i},w^v_{i+1}\}$ for each~$i \in \{0,1,\ldots,4\ell_v-1\}$ once if~$i$ is even and twice if~$i$ is odd.
    
    We next show that each edge of~$H$ lies in exactly three triangles of~$\mathcal{F}$.
    We fix~$v\in V'$ and take the indices of~$w^v_0,\ldots,w^v_{4\ell_v-1}$ modulo~$4\ell_v$.
    Call $\{a,w^v_i,w^v_{i+1}\}$ the \emph{$i$-th $a$-triangle} and $\{b_v,w^v_i,w^v_{i+1}\}$ the \emph{$i$-th $b$-triangle} of $v$.
    By construction, the multiplicities of the triangles alternate in the following ways:
    The $i$-th $b$-triangle has multiplicity~$2$ if~$i$ is odd and~$1$ if~$i$ is even.
    The $i$-th $a$-triangle has multiplicity~$1$ if~$i$ is odd and~$2$ if~$i$ is even, with the exception of multiplicity~$0$ if~$i\equiv0\mod 4$ (so the triangle $\{a,p_t,q_t\}$).
    \begin{itemize}
        \item An edge~$\{b_v,w^v_i\}$ lies in exactly the $(i-1)$-th and the $i$-th $b$-triangle of $v$. So it lies in~$1+2=3$ triangles when accounting for multiplicities.
        \item An edge~$\{a,w^v_i\}$, where $w^v_i$ is neither a $p_t$-vertex nor a $q_t$-vertex, must lie in exactly the $(i-1)$-th and the $i$-th $a$-triangle of $v$. So it lies in~$1+2=3$ triangles when accounting for multiplicities.
        \item An edge~$\{w^v_i,w^v_{i+1}\}$ with $i\not\equiv0\mod 4$ lies in exactly the $i$-th $a$-triangle and the $i$-th $b$-triangle of~$v$, so in $2+1=3$ triangles when accounting for multiplicities.
        \item The edges which remain are~$\{a,p_t\}$, $\{a,q_t\}$, and~$\{p_t,q_t\}$ for some canonical triangle~$t$. Both~$p_t$ and~$q_t$ lie consecutively on the cycle of each of the three vertices~$y\in t$, as~$p_t=w^y_j$ and~$q_t=w^y_{j+1}$ (with~$j\equiv0\mod 4$). On each of the three cycles, each of the three edges in question lies in the two triangles, one of which is $\{a,p_t,q_t\}$ with  multiplicity~$0$. The other triangle has multiplicity~$1$ and is the~$(j-1)$-th $a$-triangle for~$\{a,p_t\}$, the~$(j+1)$-th $a$-triangle for~$\{a,q_t\}$, and the $j$-th $b$-triangle (which is~$\{b_y,p_t,q_t\}$) for~$\{p_t,q_t\}$. Therefore, each edge lies in exactly~$3$ triangles, one from each cycle.
    \end{itemize}
    This accounts for all edges in~$H$ and concludes the construction of the equivalent instance~$(H,\phi,\mathcal{F})$ of \textsc{Multiset Triangle Coloring}.
    
    Since the reduction can be computed in polynomial time, it only remains to show correctness.
    To this end, first assume that~$G$ is $3$-colorable.
    We have shown above that~$G'$ is also 3-colorable in this case, so let~$\psi$ be a proper 3-coloring of~$G'$.
    We show that~$(H,\phi,\mathcal{F})$ is a yes-instance of \textsc{Multiset Triangle Coloring}.
    We color all triangles in~$\mathcal{F}$ as follows.
    All triangles~$\{b_v,w^v_{i},w^v_{i+1}\}$ with~$i$ even and all triangles~$\{a,w^v_i,w^v_{i+1}\}$ with~$i$ odd are assigned color~$\psi(v)$.
    All triangles~$\{a,w^v_{i},w^v_{i+1}\}$ with~$i$ even but not divisible by~$\ccsdesc[500]{Theory of computation~Problems, reductions and completeness}
\ccsdesc[300]{Theory of computation~Network flows}4$ come in pairs and get the two colors other than~$\psi(v)$.
    The same holds for all triangles~$\{b_v,w^v_i,w^v_{i+1}\}$ with~$i$ odd.
    Note that all three triangles sharing any edge incident to~$a$ or~$b_v$ for any~$v \in V'$ are assigned three distinct colors by construction.
    In particular, for each canonical triangle~$t=\{u,v,x_e\}$, the three triangles containing~$\{a,p_t\}$ and the three triangles containing~$\{a,q_t\}$ receive the pairwise distinct colors~$\psi(u),\psi(v),\psi(x_e)$.
    The same holds for the three triangles sharing an edge~$\{w^v_i,w^v_{i+1}\}$ with~$i$ not divisible by~$4$.
    It remains to analyze the three triangles sharing an edge~$\{p_t,q_t\}$ for some canonical triangle~$t=\{u,v,x_e\}$.
    Note that these three triangles are~$\{b_u,p_t,q_t\}, \{b_v,p_t,q_t\}$, and~$\{b_{x_e},p_t,q_t\}$.
    These three triangles are assigned colors~$\psi(u),\psi(v)$, and~$\psi(x_e)$, respectively.
    Since~$\psi$ is a proper coloring of~$G'$ and~$\{u,v,x_e\}$ is a triangle in~$G'$, it holds that these three colors are pairwise distinct, that is, the three corresponding triangles in~$\mathcal{F}$ are colored with three distinct colors.
    This concludes the proof of the forward direction.
    
    In the other direction, assume that the constructed instance of \textsc{Multiset Triangle Coloring} is a yes-instance.
    We will show that~$G$ is 3-colorable.
    To this end, let~$\rho$ be a proper coloring of the triangles in~$\mathcal{F}$.
    For each~$v \in V$, we let~$\psi$ assign vertex~$v$ the color~$\rho(\{b_v,w^v_0,w^v_1\})$.
    We first show that~$\rho(\{b_v,w^v_0,w^v_1\}) = \rho(\{b_v,w^v_i,w^v_{i+1}\})$ for each even~$i$.
    We do this inductively, so assume that~$\rho(\{b_v,w^v_0,w^v_1\}) = \rho(\{b_v,w^v_i,w^v_{i+1}\})$ for some even~$i$.
    Then, there are two triangles~$\{b_v,w^v_{i+1},w^v_{i+2}\}$ and those get the two colors other than the color of the preceding even-indexed triangle.
    Hence, $\rho(\{b_v,w^v_0,w^v_1\}) = \rho(\{b_v,w^v_{i+2},w^v_{i+3}\})$ and the argument continues for all even~$i$.
    
    Next, for each~$e = \{u,v\} \in E$ let~$t_e$ be the canonical triangle for~$e$, and consider the edge~$\{p_{t_e},q_{t_e}\}$ in~$H$.
    This edge is contained in triangles~$\{b_u,p_{t_e},q_{t_e}\}$ and~$\{b_v,p_{t_e},q_{t_e}\}$ in~$\mathcal{F}$.
    Moreover, $p_{t_e} = w^v_{i} = w^u_j$ and~$q_{t_e} = w^v_{i+1} = w^u_{j+1}$ for some~$i$ and~$j$ that are divisible by~$4$.
    Thus, the two triangles are assigned different colors and by construction, these colors are~$\psi(u)$ and~$\psi(v)$.
    This means that~$\psi(u) \neq \psi(v)$ for each edge~$e \in E$, that is, $\psi$ is a proper 3-coloring of~$G$.
    This concludes the proof.
\end{proof}

\subsection{Red-Blue Diamond Flow Partition}
\label{sec:diamond}
In this part, we introduce the problem \textsc{Red-Blue Diamond Flow Partition} and show that it is NP-hard even if the input graph is a regular directed graph.
We first formally define the problem.

\defproblem{\textsc{Red-Blue Diamond Flow Partition}}{A simple directed graph~$G=(V,A)$.}{Is there a set~$R\subseteq A$ with~$|R|=|A|/5$ such that the graph~$(V,A\setminus R)$, with capacity~$1$
on every arc, admits a fractional multi-commodity flow
routing~$2$ units from~$u$ to~$v$ for every~$(u,v)\in R$?}

We call $R$ the set of \emph{red} arcs, and $A\setminus R$ the set of \emph{blue} arcs.
Note that since the input graph is simple, it holds for each red arc~$(u,v)$ in the solution that no blue arc~$(u,v)$ exists.
Hence, each path in a flow solution has length at least~$2$.
The $2$ units of demand from one red arc therefore require at least~$4$ units of blue-arc capacity.
Since a solution contains exactly~$4$ times as many blue arcs as red arcs, it must hold that all red demands are served exclusively over paths of length~$2$ and the capacity of each blue arc is used completely in any solution.
We next show that \textsc{Red-Blue Diamond Flow Partition} is NP-hard in general.

\begin{proposition}
    \label{prop:redblue}
    \textsc{Red-Blue Diamond Flow Partition} is NP-hard even if each vertex has at least one outgoing arc.
\end{proposition}

\begin{proof}
    We show a polynomial-time many-one reduction from \textsc{Multiset Triangle Coloring}, which is NP-hard by~\cref{prop:triangle}.
    Let~$(G=(V,E),\phi,\mathcal{F})$ be an instance of \textsc{Multiset Triangle Coloring}, where~$G$ does not contain any isolated vertices.
    We construct an equivalent instance~$H=(V',A)$ of \textsc{Red-Blue Diamond Flow Partition} as follows.
    First, we set~$V' = V \cup \{u_t \mid t \in \mathcal{F}\}$, that is, we add a new vertex for each triangle in~$\mathcal{F}$.
    Note that~$\mathcal{F}$ is a multiset and we consider two triangles in~$\mathcal{F}$ different even if they consist of the same vertices (and edges).
    Since each edge in~$E$ is contained in exactly three triangles in~$\mathcal{F}$ and each such triangle contains three edges, it holds that~$|\mathcal{F}| = |E|$.
    We also add the arc~$(u_t,v)$ for each~$t \in \mathcal{F}$ and each vertex~$v$ that appears in~$t$.
    Hence, each vertex~$u_t$ has three outgoing and no incoming arcs.
    Finally, we add the two arcs~$(u,v)$ and~$(v,u)$ for each edge~$\{u,v\} \in E$.
    This concludes the construction of~$H$. See \cref{fig:H2} for an example.
    \begin{figure}
        \centering
        \begin{tikzpicture}
            \node[circle,draw,fill=green,inner sep=3pt,label=left:$v$] (u) at (0,0) {};
            \node[circle,draw,fill=red,inner sep=3pt,label=right:$w$] (v) at (2,0) {} edge (u);
            \node[circle,draw,fill=blue,inner sep=3pt,label=$u$] at (1,1) {} edge (u) edge(v);

            \node[circle,draw,inner sep=3pt,label=left:$v$] (u) at (6,0) {};
            \node[circle,draw,inner sep=3pt,label=right:$w$] (v) at (8,0) {};
            \node[circle,draw,inner sep=3pt,label=$u$] (w) at (7,1) {};
            \node[circle,draw,inner sep=3pt] (c1) at (5.5,1) {};
            \node[circle,draw,inner sep=3pt] (c2) at (7,-.6) {};
            \node[circle,draw,inner sep=3pt] (c3) at (8.5,1) {};

            \foreach \i/\j in {u/v,v/w,u/w}{
                \draw[->,bend left=10] (\i) to (\j);
                \draw[->,bend left=10] (\j) to (\i);
            }
            \foreach \i in {1,2,3}{
                \foreach \j in {u,v,w}{
                    \draw[->] (c\i) to (\j);
                }
            }
        \end{tikzpicture}
        \caption{An input graph~$G$ (left) (the set~$\mathcal{F}$ contains the unique triangle thrice) and the constructed graph~$H$ (right) in the proof of \Cref{prop:redblue}.}
        \label{fig:H2}
    \end{figure}
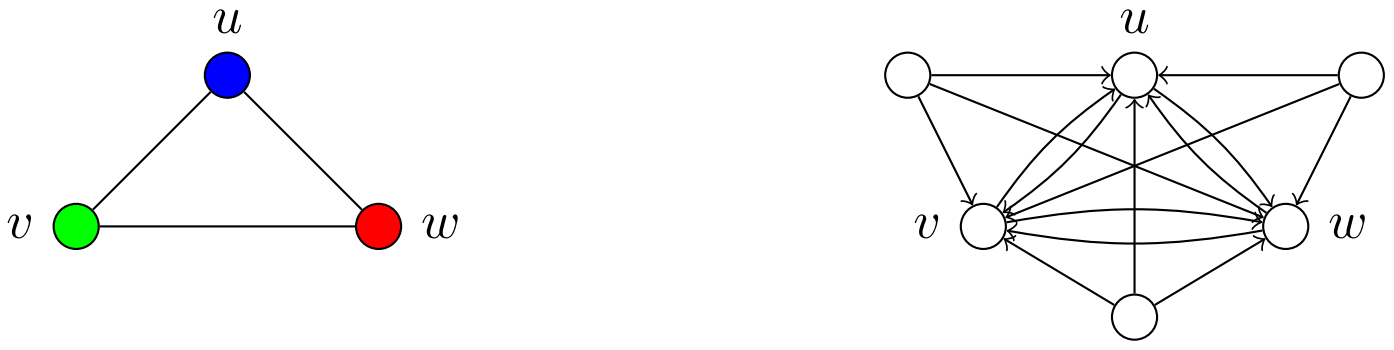
    Note that the number of arcs in~$H$ is exactly~$5|E|$ and that each vertex has at least one outgoing arc because each vertex in~$G$ has at least one incident edge and each vertex~$u_t$ has three outgoing arcs.

    Since the reduction can be computed in polynomial time, it only remains to show correctness.
    For space reasons, we defer the formal proof to an appendix and only provide a high-level description here.
    Exactly one of the arcs leaving each vertex~$u_t$ must be colored red in any solution.
    The color of the other endpoint of the arc then encodes the coloring of the triangle in a solution for \textsc{Multiset Triangle Coloring}.
    For each edge~$\{u,v\} \in E$, exactly one of the triangles containing it must choose a red arc towards~$u$ and exactly one mus choose a red arc towards~$v$ in order to use the capacities of the arcs~$(u,v)$ and~$(v,u)$.
    Since each triangle contains vertices of three distinct colors, the three triangles containing~$\{u,v\}$ will have different colors assigned.
\end{proof}

Our next goal is to construct a gadget that makes the directed graph regular.

\begin{proposition}
    \label{prop:regular}
    Given an instance~$G$ of \textsc{Red-Blue Diamond Flow Partition}, where the input graph is a directed~$r$-regular graph and~$r$ is divisible by~$5$, it is NP-hard to distinguish between the case where~$G$ is a no-instance and the case where a solution exists in which exactly~$\nicefrac{r}{5}$ arcs entering and leaving each vertex in~$G$ are colored red.
\end{proposition}

\begin{proof}
    We present a regularization step, that is, we reduce from \textsc{Red-Blue Diamond Flow Partition}, which is NP-hard by \cref{prop:redblue}.
    Let~$G=(V,A)$ be an instance of \textsc{Red-Blue Diamond Flow Partition} where each vertex has at least one outgoing arc.
    Let~$V = \{v_1,v_2,\ldots,v_n\}$ and let~$m = |A|$.
    We assume without loss of generality that~$n \geq 3$ and that~$m \geq 5$ is divisible by~$5$ (all other instances are trivial).
    Before we present the regularization step in detail, we first give an intuitive description.
    The idea is to start with a large vertex set and add many copies of the input graph~$G$ in such a way that each vertex plays the role of each vertex in~$V$ in exactly one copy.
    The in- and out-degree of each vertex in the constructed graph is then exactly~$m$.
    We will also ensure that a solution for the constructed instance of \textsc{Red-Blue Diamond Flow Partition} must consist of an independent solution for each copy of~$G$.
    In this way, we can show that the constructed instance is a yes-instance if and only if the original instance~$G$ is.

    We now present the reduction in detail, that is, we will construct a directed $m$-regular graph~$H$ such that~$H$ is a yes-instance of \textsc{Red-Blue Diamond Flow Partition} if and only if~$G$ is.
    Moreover, if~$G$ is a yes-instance, then we will construct a solution for~$H$ in which each vertex has exactly~$\nicefrac{m}{5}$ incoming and outgoing red arcs.
    
    We first use a result by Balbuena~\cite{Balbuena09} to construct an~$n$-regular bipartite (undirected simple) graph~$B=(L \cup R,E)$ with~$|L| = |R| \in O(n^3)$ and with no cycles of length~$4$ or~$6$.
    Although not explicitly analyzed by Balbuena, it is easy to see that the construction can be performed in polynomial time.
    By Hall's marriage theorem~\cite{Hall35}, $B$ contains a perfect matching~$M_1$.
    Removing the edges of~$M_1$ leaves an~$n-1$-regular bipartite graph and we can again apply Hall's marriage theorem to inductively obtain perfect matchings~$M_2,M_3,\ldots,M_n$.
    Note that each edge of~$B$ is then contained in exactly one of the perfect matchings.
    The vertex set of~$H$ is~$L$.
    For each~$r \in R$, we add a copy~$G_r$ of~$G$ to~$H$ as follows.
    Let~$\ell^r_i$ be the vertex in~$L$ such that~$\{\ell^r_i,r\} \in M_i$, that is, there is an edge between~$r$ and~$\ell^r_i$ in~$M_i$.
    For each~$r \in R$ and each arc~$(v_i,v_j) \in A$, we add the arc~$(\ell^r_i,\ell^r_j)$ to~$H$.
    Note that in~$G_r$, the vertex~$\ell^r_i$ exactly plays the role of~$v_i$ in~$G$.
    This concludes the construction of~$H$.

    We next show that~$H$ is a simple directed graph.
    In order to do so, we show that any two copies~$G_{r_1}$ and~$G_{r_2}$ share at most one vertex.
    Recall that each vertex in~$G$ has at least one outgoing arc.
    Hence, if~$G_{r_1}$ and~$G_{r_2}$ contain two common vertices~$\ell_1$ and~$\ell_2$, then~$\{\ell_1,r_1\}, \{\ell_1,r_2\}, \{\ell_2,r_1\}$, and~$\{\ell_2,r_2\}$ are all edges in~$B$.
    This contradicts that~$B$ does not contain any cycle of length~$4$.
    Hence, between any pair of vertices in~$L$, the graph~$H$ contains only arcs corresponding to one copy of~$G$.
    Since~$G$ is a simple directed graph, so is~$H$.

    We next show that~$H$ is~$m$-regular.
    For each~$\ell \in L$ and each~$i \in [n]$, there is exactly one vertex~$r^\ell_i$ with edge~$\{\ell,r^\ell_i\} \in M_i$.
    This edge produces exactly~$\outdeg_G(v_i)$ outgoing arcs for~$\ell$ in~$H$ and exactly~$\indeg_G(v_i)$ incoming arcs at~$\ell$ in~$H$.
    Summed over all~$i \in [n]$, this shows that both the in- and out-degree of each vertex~$\ell \in L$ is exactly~$m$ in~$H$.

    Since the construction of~$B$ takes polynomial time and all other steps also clearly take polynomial time as the size of~$H$ is in~$O(n^3m)$, it only remains to show correctness.
    To this end, first assume that~$G$ is a yes-instance of \textsc{Red-Blue Diamond Flow Partition} and let~$S$ be the set of red arcs in a solution.
    Then, also~$H$ is a yes-instance, because we can copy the solution~$S$ for each copy~$G_r$.
    It holds for each vertex~$\ell \in L$ that exactly~$\nicefrac{m}{5}$ incoming and outgoing arcs for~$\ell$ are colored red this way.
    In particular, exactly one fifth of all arcs are colored red.
    Moreover, the remaining blue arcs can fulfill the red demands in the same way as in the solution for~$G$ as each arc belongs to a unique copy.

    Before we show the backward direction, we first consider the underlying undirected graph~$H'$ of~$H$, that is, $H'$ is obtained from~$H$ by replacing each arc by an undirected edge between the same two vertices (and removing parallel edges that are introduced for arcs~$(u,v)$ and~$(v,u)$).
    We show that if~$H'$ contains a triangle~$\{u,v,w\}$, then all arcs in~$H$ between~$u,v$, and~$w$ belong to the same copy~$G_r$ of~$G$.
    Assume towards a contradiction that this is not the case and the arcs belong to at least two distinct copies.
    First, note that the three edges cannot correspond to exactly two copies as one copy would then contain two arcs corresponding to two distinct edges of the triangle and therefore all three vertices while a second copy would contain an arc between two of the vertices, that is, the two copies share at least two vertices, a contradiction to the above argument showing that two copies overlap in at most one vertex.
    Hence, the arcs belong to three distinct copies.
    Let the arc between~$u$ and~$v$ belong to~$G_{r_1}$, the arc between~$v$ and~$w$ belong to~$G_{r_2}$, and let the arc between~$u$ and~$w$ belong to~$G_{r_3}$.
    Then, $B$ contains the edges~$\{u,r_1\}, \{u,r_3\}, \{v,r_1\}, \{v,r_2\}, \{w,r_2\}$, and~$\{w,r_3\}$, a contradiction to~$B$ not containing any cycle of length~$6$.
    This shows that all arcs in~$H$ that correspond to a triangle in~$H'$ belong to one copy of~$G$.

    We can now formally prove the backward direction.
    To this end, assume that~$H$ has a solution~$S$ (which is not necessarily regular).
    Pick any~$r \in R$ and consider the copy~$G_r$ of~$G$ in~$H$.
    Let~$S_r$ be the set of arcs in~$S$ that are arcs of~$G_r$.
    We will show that~$S_r$ corresponds to a solution for~$G$.
    Note that any demand for an arc in~$S_r$ has to be satisfied via paths of length exactly 2.
    Let such a path be~$((u,v),(v,w))$.
    Since~$(u,w)$ is a demand, the arc~$(u,w)$ exists in~$H$, that is, $\{u,v,w\}$ is a triangle in~$H'$.
    This shows that all demands for~$G_r$ are satisfied via paths such that all arcs in the path belong to~$G_r$.
    Hence, $m - |S_r| = 4|S_r|$, which implies~$|S_r| = \nicefrac{m}{5}$.
    Thus, $G$ is a yes-instance of \textsc{Red-Blue Diamond Flow Partition}.
    This concludes the proof.
\end{proof}

\subsection{The Final Reduction}

Using the result of the previous section, we can now show our first main result: \textsc{Demand-Aware Throughput} is NP-hard, even if the input matrix is doubly stochastic.
This resolves an open problem posed by Bentert, Avin, and Schmid~\cite{BAS26}.

\begin{theorem}
    \label{thm:doublystochastic}
    \textsc{Demand-Aware Throughput} is NP-hard, even if the input matrix is doubly stochastic.
\end{theorem}

\begin{proof}
    We reduce from the version of \textsc{Red-Blue Diamond Flow Partition} on regular directed graphs, whose hardness is shown in~\cref{prop:regular}.
    Let~$G=(V,A)$ be an instance of \textsc{Red-Blue Diamond Flow Partition}, where~$G$ is a directed $r$-regular graph and~$r$ is divisible by~$5$.
    Let~$V = [n]$.
    We first define a couple of values that will be repeatedly used throughout the proof.
    Let~$s = 2n-1 - \nicefrac{4r}{5}$, $t = 2n-1 - \nicefrac{2r}{15}$, and~$\kappa = \nicefrac{t}{2n-1}$.
    Since~$r$ is divisible by~$5$, it holds that~$s$ is an integer.
    Moreover, $0<\kappa<1$ as~$0<\nicefrac{2r}{15}<\nicefrac{2n}{15}<2n-1$.
    We also define two matrices.
    Let~$\mathcal{N} = (a_{i,j})_{i,j \in [n]}$ and~$\mathcal{M} = (b_{i,j})_{i,j \in [n]}$ be defined by
    \[a_{i,j} = \begin{cases}
        s & \text{ if } i=j,\\
        \nicefrac{2}{3} & \text{ if } (i,j) \in A, \text{ and}\\
        0 & \text{ otherwise,}
    \end{cases}\]
    and~$b_{i,j} = \nicefrac{a_{i,j}}{t}$.
    Note that each row and column of~$\mathcal{N}$ sums to~$s + \nicefrac{2r}{3} = t$ and~$\mathcal{M}$ is therefore doubly stochastic.
    The equivalent instance of~\textsc{Demand-Aware Throughput} is~$(\mathcal{M},\kappa)$.
    Since the reduction can be computed in polynomial time, it only remains to show correctness.
    To this end, we use the equivalent formulation, where we are supposed to build a~$(2n-1)$-regular directed graph, where each arc has capacity~$1$ and the task is to host~$(2n-1)\kappa \mathcal{M} = t \mathcal{M} = \mathcal{N}$.

    We start with the forward direction.
    Assume that the original instance~$G$ of \textsc{Red-Blue Diamond Flow Partition} is a yes-instance and let~$S$ be the red arcs in a solution such that each vertex in~$G$ has exactly~$\nicefrac{r}{5}$ incoming and outgoing red arcs.
    We construct a directed~$(2n-1)$-regular graph~$H=([n],A')$ that can host~$\mathcal{N}$ as follows.
    We add~$s$ self-loops at each vertex~$i \in [n]$.
    Moreover, for each blue arc~$(i,j) \in A \setminus S$, we also add the arc~$(i,j)$ to~$H$.
    Note that each vertex has exactly~$s+\nicefrac{4r}{5} = 2n-1$ incoming and outgoing arcs, that is, $H$ is~$(2n-1)$-regular.
    The demand of~$s$ from~$i$ to~$i$ can be served via the~$s$ self-loops at each vertex.
    All demands of~$\nicefrac{2}{3}$ that correspond to blue arcs can be satisfied directly, leaving a capacity of~$\nicefrac{1}{3}$ for each such arc.
    The demand of~$\nicefrac{2}{3}$ for the remaining (red) arcs can be satisfied via these remaining capacities in the same way that the demands for~$S$ can be satisfied via blue arcs in~$G$ (scaled by a factor of~$\nicefrac{1}{3}$).

    We now show the backward direction.
    Assume that the instance~$(\mathcal{M},\kappa)$ of \textsc{Demand-Aware Throughput} is a yes-instance and let~$H$ be a directed~$(2n-1)$-regular graph that can host~$\mathcal{N}$.
    Note that at most~$ns$ arcs (all self-loops and exactly~$s$ self-loops at each vertex) can satisfy a demand of 1 directly.
    Any involvement of further self-loops can be transferred to the first~$s$ self-loops at each vertex, so we may ignore any further self-loops without invalidating the solution.
    All other arcs can satisfy at most~$\nicefrac{2}{3}$ demand directly and the remaining capacity of~$\nicefrac{1}{3}$ can be used to serve demands over paths of length at least~$2$.
    Thus, the overall demand that can be satisfied by all~$n(2n-1)$ arcs is at most~$sn + (2n-1-s)n (\nicefrac{2}{3} + \nicefrac{1}{6}) = (2n-1-\nicefrac{4r}{5})n+(\nicefrac{4r}{5})n(\nicefrac{5}{6}) = (2n-1)n - \nicefrac{4rn}{5} + \nicefrac{2rn}{3} = (2n-1)n - \nicefrac{2rn}{15} = (2n-1-\nicefrac{2r}{15})n = tn$, which is the sum of all entries in~$\mathcal{N}$.
    Thus, each vertex has exactly~$s$ self-loops in any solution and each other arc in any solution satisfies a demand of~$\nicefrac{2}{3}$ directly and uses its remaining capacity of~$\nicefrac{1}{3}$ fully to serve demands over paths of length~$2$.
    Note that this implies that all non-self-loop arcs of any solution are a subgraph of~$G$ with exactly~$\nicefrac{4|A|}{5}$ arcs.
    Color these arcs in~$G$ blue and all other arcs red.
    Each red arc corresponds to a demand of~$\nicefrac{2}{3}$ in~$\mathcal{N}$, which is routed through the blue arcs using their remaining capacities of~$\nicefrac{1}{3}$.
    Scaling this routing by a factor of~$3$ therefore satisfies a demand of~$2$ for each red arc without exceeding the unit capacities of the blue arcs in~$G$.
    Thus, $G$ is a yes-instance of \textsc{Red-Blue Diamond Flow Partition}, concluding the proof.
\end{proof}

We mention that all problems considered in this section are contained in NP: a coloring for \textsc{Multiset Triangle Coloring} can trivially be verified in polynomial time (and can be encoded in polynomially many bits). For all other problems, once a solution (a polynomial-size (multi-)set) is guessed, the remaining flow problem can be solved in polynomial time by a polynomial-size linear program.
Thus, all NP-hardness results also extend to NP-completeness.

\section{Throughput One}
\label{sec:thesis}
In this section, we show that if the input matrix is not assumed to be doubly stochastic, then \textsc{Demand-Aware Throughput} remains NP-hard even for~$\kappa=1$.
We also show that this hardness holds even if each row and column of the input matrix contains at most three non-zero entries.
This is practically relevant as measurements of datacenter workloads have found sparse communication patterns at both the server and service level~\cite{BMCMMS12,KSGPC09}.
To show this second main result, we reduce from \textsc{(2,3)-SAT}, a variant of \textsc{Satisfiability}, where each clause contains two or three (distinct) literals and each variable appears exactly twice positive and twice negated.
This variant is known to be NP-hard~\cite{BerKS03}.
Before we present the reduction, we first introduce a notion that will be useful for the following proof.
A vertex~$v$ is a \emph{sink} for a demand matrix~$\mathcal{M}$  if no feasible routing for~$\kappa=1$ in any directed~$(2n-1)$-regular multigraph with capacities~$\nicefrac{1}{(2n-1)}$ can use~$v$ to forward flow originating at another vertex.
A sink may still originate flow itself and need not have outdegree zero.
The important point is that if a row or column of~$\mathcal{M}$ sums to~$1$, then the respective vertex must be a sink, because either its outgoing or incoming capacity is already completely required by the demands originating or ending there, respectively.

\begin{theorem}
    \label{thm:thesis}
    \textsc{Demand-Aware Throughput} is NP-hard even if~$\kappa = 1$ and each row and column of the input matrix contains at most~$3$ non-zero entries.
\end{theorem}

\begin{proof}
    We present a polynomial-time many-one reduction from \textsc{$(2,3)$-SAT}, which is known to be NP-hard~\cite{BerKS03}.
    Let~$\Phi$ be an instance of \textsc{$(2,3)$-SAT}, with variables~$x_1,\ldots,x_p$ and clauses~$C_1,\ldots,C_m$.
    For a literal~$\ell$, we use~$\neg \ell$ to denote its complementary literal.
    Since each variable has four occurrences and each clause contains at most three literals, it holds that~$m \geq \nicefrac{4p}{3} \geq p$.
    Let~$k$ be the smallest power of two such that~$k\geq\max\{m,4\}$ and let~$\lambda= \nicefrac{1}{(8k)}$.
    Note that~$0 < \lambda \leq \nicefrac{1}{32}$.

    We first describe the vertices of the constructed instance.
    For each variable~$x_i$, we introduce five vertices~$L_i,x_i,\neg x_i,y_{x_i}$, and~$y_{\neg x_i}$.
    The vertices~$x_i$ and~$\neg x_i$ represent the two literals of~$x_i$, and the choice of an outgoing arc at~$L_i$ will encode its truth assignment.
    See \cref{fig:variable} for an example that also includes the demands between them that we construct later.
    \begin{figure}[t]
        \centering
        \begin{tikzpicture}[yscale=.95]
            \node[circle,draw,inner sep=3pt,label=$L_i$] (L) at (1,3.5) {};
            \node[circle,draw,inner sep=3pt,label=left:$x_i$] (x) at (0,2) {};
            \node[circle,draw,inner sep=3pt,label=right:$\neg x_i$] (nx) at (2,2) {};
            \node[circle,draw,inner sep=2pt,label=left:$y_{x_i}$] (y) at (0,0.5) {};
            \node[circle,draw,inner sep=2pt,label=right:$y_{\neg x_i}$] (ny) at (2,0.5) {};

            \draw[->] (0,4) to node[midway,circle,fill=white,inner sep=1pt] {$\nicefrac{7}{8}$} (L);
            \draw[->] (y) to node[midway,fill=white,inner sep=1pt] {$1-\lambda$} (-1,-1);
            \draw[->] (y) to node[midway,fill=white,inner sep=1pt] {$1-\lambda$} (.75,-1);
            \draw[->] (ny) to node[midway,fill=white,inner sep=1pt] {$1-\lambda$} (1.25,-1);
            \draw[->] (ny) to node[midway,fill=white,inner sep=1pt] {$1-\lambda$} (3,-1);

            \draw[->] (L) to node[midway,circle,fill=white,inner sep=2pt] {$\lambda$} (x) {};
            \draw[->] (L) to node[midway,circle,fill=white,inner sep=2pt] {$\lambda$} (nx) {};
            \draw[->,bend left=25] (x) to node[midway,circle,fill=white,inner sep=2pt] {$1-\lambda$} (nx) {};
            \draw[->,bend left=25] (nx) to node[midway,circle,fill=white,inner sep=2pt] {$1-\lambda$} (x) {};
            \draw[->] (x) to node[midway,fill=white,inner sep=1pt] {$1-2\lambda$} (y) {};
            \draw[->] (nx) to node[midway,fill=white,inner sep=1pt] {$1-2\lambda$} (ny) {};
        \end{tikzpicture}
        \caption{The demand construction for a variable~$x_i$. Only the vertex~$L_i$ receives demand from outside the gadget and only the vertices~$y_{x_i}$ and~$y_{\neg x_i}$ originates demand for the outside. Demands for auxiliary vertices are omitted.}
        \label{fig:variable}
    \end{figure}
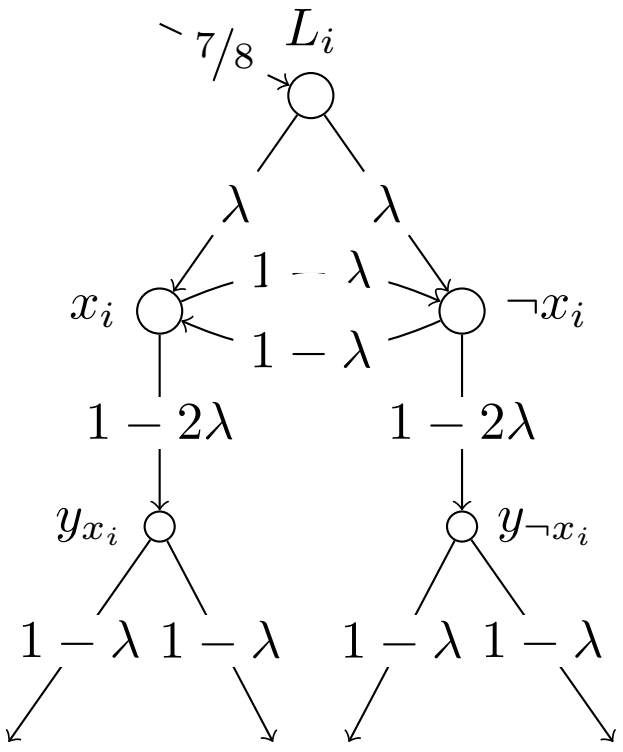
    We also introduce a vertex~$c_j$ for every clause~$C_j$ and a vertex~$d_j$ for every clause with three literals.
    These vertices together with the vertices~$y_{\ell}$ for literals~$\ell$ that appear in~$C_j$ form the clause gadgets; see \cref{fig:clause} for an illustration.
    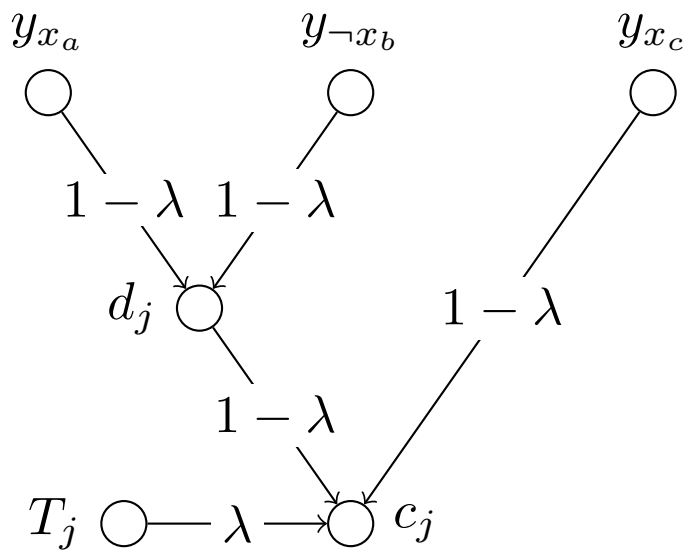
\begin{figure}[t]
        \centering
        \begin{tikzpicture}[yscale=.95]
            \node[circle,draw,inner sep=3pt,label=$y_{x_a}$] (a) at (0,3) {};
            \node[circle,draw,inner sep=3pt,label=$y_{\neg x_b}$] (b) at (2,3) {};
            \node[circle,draw,inner sep=3pt,label=$y_{x_c}$] (c) at (4,3) {};
            \node[circle,draw,inner sep=3pt,label=left:$d_j$] (d) at (1,1.5) {};
            \node[circle,draw,inner sep=3pt,label=right:$c_j$] (C) at (2,0) {};
            \node[circle,draw,inner sep=3pt,label=left:$T_j$] (T) at (.5,0) {};

            \draw[->] (a) to node[midway,fill=white,inner sep=1pt] {$1-\lambda$} (d);
            \draw[->] (b) to node[midway,fill=white,inner sep=2pt] {$1-\lambda$} (d);
            \draw[->] (c) to node[midway,fill=white,inner sep=2pt] {$1-\lambda$} (C);
            \draw[->] (d) to node[midway,fill=white,inner sep=2pt] {$1-\lambda$} (C);
            \draw[->] (T) to node[midway,fill=white,inner sep=2pt] {$\lambda$} (C);
        \end{tikzpicture}
        \caption{The demand construction for a clause~$C_j=(x_a \lor \neg x_b \lor x_c)$. Demands for auxiliary vertices are omitted.}
        \label{fig:clause}
    \end{figure}    

    Next, we present a global gadget.
    Intuitively, this gadget supplies some demand to all variables that must reach each clause and can only travel through variables that appear in the clause and whose assignment aligns with the clause.
    If we used a single vertex for this, the vertex would have demand towards many more than three vertices.
    For this reason, we start with~$k$ vertices~$T_1,T_2,\ldots,T_k$ and build a gadget that allows some demand to be sent from any~$T_i$ to any vertex~$L_j$.
    To make the construction simpler, we also add dummy vertices~$L_{p+1},L_{p+2},\ldots,L_k$.
    Between them, we add two complete binary trees with~$k$ leaves each and identify their roots into a single vertex~$b^*$.
    The first tree has leaves~$T_1,\ldots,T_k$ and is directed towards~$b^*$.
    The second tree has leaves~$L_1,\ldots,L_k$ and is directed away from~$b^*$.
    We call the former the \emph{in-tree} and the latter the \emph{out-tree}.
    The non-leaf vertices of both trees are new vertices and both trees only share the vertex~$b^*$.
    Let~$\overline{B}$ and~$B$ be their respective sets of internal vertices, excluding~$b^*$.
    See \cref{fig:tree} for an illustration.
    \begin{figure}[t]
        \centering
        \begin{tikzpicture}
            \foreach \i in {1,2,3,4}{
                \node[circle,draw,inner sep=3pt,label=$T_{\i}$] at (2*\i,2) (t\i) {};
                \node[circle,draw,inner sep=3pt,label=below:$L_{\i}$] at (2*\i,-2) (l\i) {};
            }
            
            \foreach \i in {1,2}{
                \node[circle,draw,inner sep=3pt] at (4*\i-1,1) (a\i) {};
                \node[circle,draw,inner sep=3pt] at (4*\i-1,-1) (c\i) {};
            }
            
            \node[circle,draw,inner sep=3pt,label=right:$~b^*$] at (5,0) (b) {};

            \foreach \i/\j in {t1/a1,t2/a1,t3/a2,t4/a2,a1/b,a2/b,b/c1,b/c2,c1/l1,c1/l2,c2/l3,c2/l4}{
                 \draw[->] (\i) to node[midway,circle,fill=white,inner sep=2pt] {$\nicefrac{7}{8}$} (\j);
            }
        \end{tikzpicture}
        \caption{An example of the construction of the in-tree and the out-tree for~$k=4$.}
        \label{fig:tree}
    \end{figure}
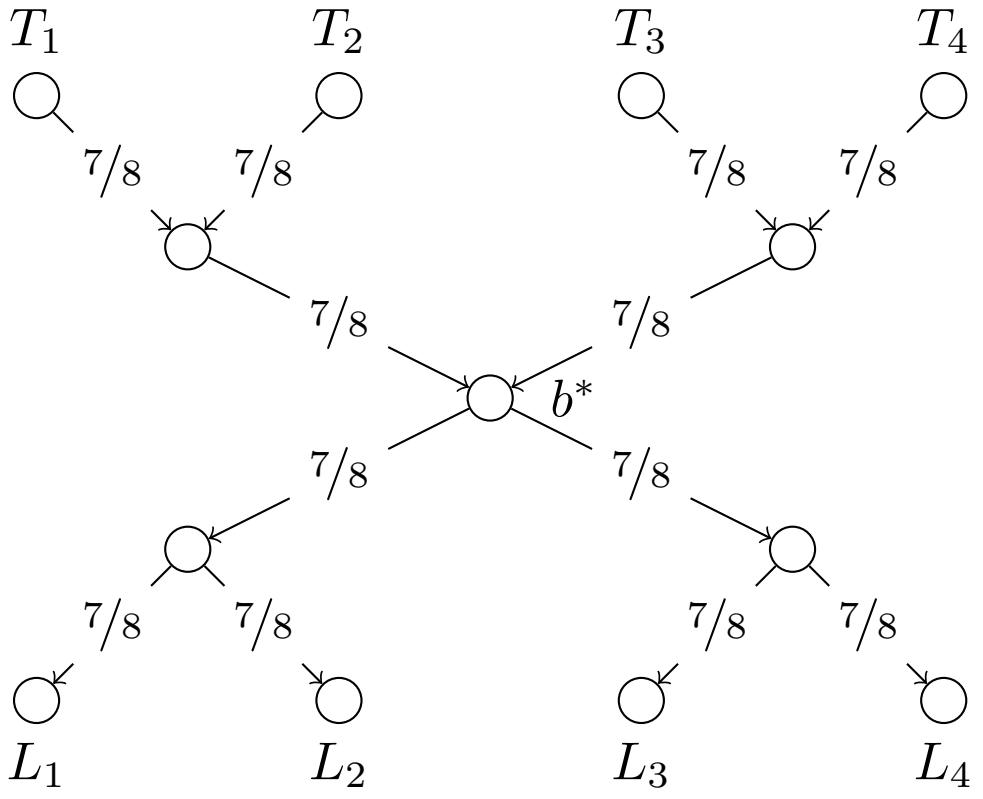

    Let~$W$ be the set of all vertices introduced so far.
    For every~$v\in W$, we introduce four new auxiliary vertices~$\mathrm{In}_v,\mathrm{Out}_v,\mathrm{In}^S_v$, and~$\mathrm{Out}^S_v$.
    Let~$V$ be the set of all introduced vertices, both in~$W$ and the additional auxiliary vertices.
    Let~$n=|V|$ and identify~$V$ with~$[n]$, that is, pick an arbitrary bijection between~$V$ and~$[n]$.
    
    We next define a matrix~$\mathcal{N}=(a_{u,v})_{u,v\in V}$ such that~$\mathcal{M} = \nicefrac{\mathcal{N}}{2n-1}$ will be our doubly substochastic input matrix.
    That is, $(\mathcal{M},1)$ will be a yes-instance of \textsc{Demand-Aware Throughput} if and only if~$\Phi$ is satisfiable.
    Every entry not explicitly specified below is zero.

    We start with demands for variables and clauses.
    For each~$i\in[p]$, let~$a_{L_i,x_i}=a_{L_i,\neg x_i}=\lambda$, $a_{x_i,\neg x_i} = a_{\neg x_i, x_i} = 1 - \lambda$, and~$a_{x_i,y_{x_i}} = a_{\neg x_i, y_{\neg x_i}} = 1 - 2 \lambda$.
    For a clause~$C_j=\{\ell_1,\ell_2\}$ with two literals, let~$a_{y_{\ell_1},c_j}=a_{y_{\ell_2},c_j}=1-\lambda$.
    For a clause~$C_j=\{\ell_1,\ell_2,\ell_3\}$ with three literals, fix any ordering of its literals and let~$a_{y_{\ell_1},d_j} = a_{y_{\ell_2},d_j} = a_{d_j,c_j} = a_{y_{\ell_3},c_j} = 1-\lambda$.
    Thus, each vertex~$y_\ell$ has demands of value~$1-\lambda$ towards exactly two clause vertices (either~$c_j$ or~$d_j$), and each~$c_j$ and~$d_j$ receives exactly two such demands (where one of these demands for~$c_j$ can come from~$d_j$).
    We also set~$a_{T_j,c_j}=\lambda$ for all~$j\in[m]$ and~$a_{T_i,L_i}=\lambda$ for all~$m<i\leq k$.
    Note that the latter demands end at dummy vertices because~$m\geq p$.

    We now define the demands within the two trees and the demands involving auxiliary vertices.
    For every non-root vertex~$v$ of the in-tree with parent~$u$, we set~$a_{v,u}=\nicefrac{7}{8}$.
    For every non-root vertex~$v$ of the out-tree with parent~$u$, set~$a_{u,v}=\nicefrac{7}{8}$.
    For every~$v\in W$, we set~$a_{\mathrm{In}^S_v,\mathrm{In}_v} = a_{\mathrm{Out}_v,\mathrm{Out}^S_v}=2n-1$.
    Moreover, we build demands between each vertex~$v \in W$ and~$\mathrm{In}_v$ and~$\mathrm{Out}_v$ as follows.
    See also \cref{fig:aux,tab:demands} for an overview.
    \begin{figure}[t]
        \centering
        \begin{tikzpicture}
            \node[circle,draw,inner sep=3pt,label=$\mathrm{In}^S_v$] (a) at (-4,0) {};
            \node[circle,draw,inner sep=3pt,label=$\mathrm{In}_v$] (b) at (-2,0) {};
            \node[circle,draw,inner sep=3pt,label=$v$] (c) at (0,0) {};
            \node[circle,draw,inner sep=3pt,label=$\mathrm{Out}_v$] (d) at (2,0) {};
            \node[circle,draw,inner sep=3pt,label=$\mathrm{Out}^S_v$] (e) at (4,0) {};

            \draw[->] (a) to node[midway,circle,fill=white,inner sep=2pt] {$2n-1$} (b);
            \draw[->] (b) to node[midway,circle,fill=white,inner sep=2pt] {$a_1$} (c);
            \draw[->] (c) to node[midway,circle,fill=white,inner sep=2pt] {$a_2$} (d);
            \draw[->] (d) to node[midway,circle,fill=white,inner sep=2pt] {$2n-1$} (e);
        \end{tikzpicture}
        \caption{The demand construction involving auxiliary vertices. The demands~$a_1$ and~$a_2$ depend on the vertex~$v$ and are depicted in \cref{tab:demands}.}
        \label{fig:aux}
    \end{figure}
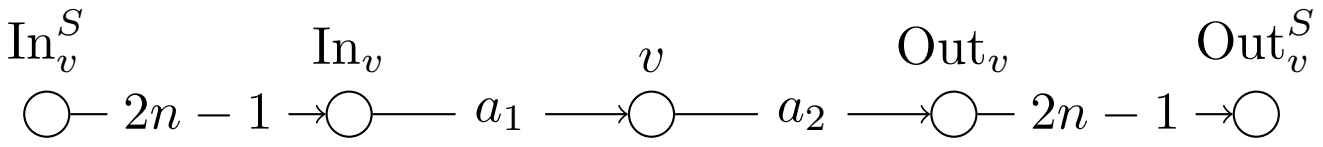%
    \begin{table}[t]
        \caption{The constructed demands (in $\mathcal{N}$) for pairs~$(\mathrm{In}_v,v)$ and~$(v,\mathrm{Out}_v)$ for each~$v \in W$.}
        \centering
        \begin{tabular}{l|c|c}
            $v$ & $a_{\mathrm{In}_v,v}$ & $a_{v,\mathrm{Out}_v}$\\
            \hline
            $L_i$ with~$i\leq p$ & $2n-2$ & $2n-2$\\
            $L_i$ with~$i>p$ & $2n-2$ & $2n-1$\\
            $x_i, \neg x_i$ & $2n-3$ & $2n-3$\\
            $y_{x_i}, y_{\neg x_i}$ & $2n-2$ & $2n-3$\\
            $c_j$ & $0$ & $2n-1$\\
            $d_j$ & $2n-3$ & $2n-2$\\
            $T_i$ & $2n-1$ & $2n-2$\\
            $b^*$ & $2n-3$ & $2n-3$\\
            $v\in\overline{B}$ & $2n-3$ & $2n-2$\\
            $v\in B$ & $2n-2$ & $2n-3$\\
        \end{tabular}
        \label{tab:demands}
    \end{table}
    
    For each~$i \leq p$, we set
    \begin{align*}
    a_{\mathrm{In}_{L_i},L_i} = a_{L_i,\mathrm{Out}_{L_i}} &= 2n-2,\\
    a_{\mathrm{In}_{x_i},x_i} = a_{x_i,\mathrm{Out}_{x_i}} = a_{\mathrm{In}_{\neg x_i},\neg x_i} = a_{\neg x_i,\mathrm{Out}_{\neg x_i}} &= 2n-3,\\
    a_{\mathrm{In}_{y_{x_i}},y_{x_i}} = a_{\mathrm{In}_{y_{\neg x_i}},y_{\neg x_i}} &= 2n-2, \text{ and}\\
    a_{y_{x_i},\mathrm{Out}_{y_{x_i}}} = a_{y_{\neg x_i},\mathrm{Out}_{y_{\neg x_i}}} &= 2n-3.
    \end{align*}
    For each clause~$C_j$, we set~$a_{c_j,\mathrm{Out}_{c_j}} = 2n-1$ (and we do not add any demand from~$\mathrm{In}_{c_j}$ to~$c_j$).
    If~$C_j$ contains three literals, we also set~$a_{\mathrm{In}_{d_j},d_j} = 2n-3$ and~$a_{d_j,\mathrm{Out}_{d_j}} = 2n-2$.
    We conclude with the auxiliary vertices for vertices in the two trees.
    For each~$L_i$ with~$i > p$, we set~$a_{\mathrm{In}_{L_i},L_i} = 2n-2$ and~$a_{L_i,\mathrm{Out}_{L_i}}=2n-1$.
    For each~$i \in [k]$, we set~$a_{\mathrm{In}_{T_i},T_i} = 2n-1$ and~$a_{T_i,\mathrm{Out}_{T_i}}=2n-2$.
    For~$b^*$, we set~$a_{\mathrm{In}_{b^*},b^*} = a_{b^*,\mathrm{Out}_{b^*}} = 2n-3$.
    For each vertex~$v \in B$, we set~$a_{\mathrm{In}_v,v} = 2n-3$ and~$a_{v,\mathrm{Out}_v}=2n-2$.
    Finally, for each vertex~$v \in \overline{B}$, we set~$a_{\mathrm{In}_v,v} = 2n-2$ and~$a_{v,\mathrm{Out}_v} = 2n-3$.
    Note that every auxiliary vertex is a sink, because its row or column sum is~$2n-1$.
    Moreover, each row and column of~$\mathcal{N}$ (and therefore of~$\mathcal{M}$) contains at most~$3$ non-zero entries.
    This is immediately clear for all auxiliary vertices.
    All vertices in~$W$ except for vertices~$c_j$ have incoming and/or outgoing demand to at most~$2$ non-auxiliary vertices and to exactly one auxiliary vertex.
    Finally, each vertex~$c_j$ has incoming demand from exactly three vertices, but from no auxiliary vertices.
    This concludes the construction of~$\mathcal N$ and therefore also of~$\mathcal{M}$.

    We next show that each row and column of~$\mathcal{N}$ sums to at most~$2n-1$.
    This shows that~$\mathcal{M}$ is doubly substochastic.
    Let~$\rho(v)=\sum_{w\in V}a_{v,w}$ and~$\gamma(v)=\sum_{w\in V}a_{w,v}$ denote the row and column sums of~$\mathcal N$ at~$v$, respectively.
    For~$i\in[p]$, we have~$\rho(L_i)=2n-2+2\lambda$ and~$\gamma(L_i)=2n-1-\nicefrac{1}{8}$.
    Each literal vertex~$\ell \in \{x_i,\neg x_i\}$ satisfies~$\rho(\ell)=2n-1-3\lambda$ and~$\gamma(\ell)=2n-2$.
    Moreover, $\rho(y_\ell)=\gamma(y_\ell)=2n-1-2\lambda$.
    For each vertex~$d_j$, we have~$\rho(d_j)=2n-1-\lambda$ and~$\gamma(d_j)=2n-1-2\lambda$, whereas~$\rho(c_j)=2n-1$ and~$\gamma(c_j)=2-\lambda$.
    For~$p<i\leq m$, we have~$\rho(L_i)=2n-1$ and~$\gamma(L_i)=2n-1-\nicefrac{1}{8}$.
    For each~$i>m$, it holds that~$\rho(L_i)=2n-1$ and~$\gamma(L_i)=2n-1-\nicefrac{1}{8}+\lambda$.
    Each~$T_i$ satisfies~$\rho(T_i)=2n-1-\nicefrac{1}{8}+\lambda$ and~$\gamma(T_i)=2n-1$.
    For internal in-tree vertices~$v\in\overline{B}$, we have~$\rho(v)=2n-1-\nicefrac{1}{8}$ and~$\gamma(v)=2n-1-\nicefrac{1}{4}$.
    For internal out-tree vertices~$v\in B$, these values are swapped.
    At the common root~$b^*$, we have~$\rho(b^*)=\gamma(b^*)=2n-1-\nicefrac{1}{4}$.
    Finally, every auxiliary vertex has one of its two sums equal to~$2n-1$ and the other at most~$2n-1$.
    Thus, $\mathcal{M}$ is doubly substochastic and~$\rho(v)>2n-2$ for every~$v\in W$.
    Moreover, the auxiliary vertices, clause vertices~$c_j$, vertices~$T_i$, and vertices~$L_i$ with~$i>p$ are all sinks.

    The number of vertices is in~$O(k) = O(m)$, and all numbers used in the construction have polynomial encoding length.
    Hence, the reduction can be computed in polynomial time, and it only remains to show correctness.
    Before doing so, we first define~$F\subseteq W\times W$ to be the set of ordered pairs for which we specified a demand of value at least~$7/8$.
    These are precisely the tree demands, the demands between~$x_i$ and~$\neg x_i$ (in both directions) for each~$i \in [p]$, and the demands involving the vertices~$y_{x_i},y_{\neg x_i}$, and~$d_{j}$.
    All other non-zero demands within~$W$ have value~$\lambda$.
    We also define~$q_v=2n-1-a_{v,\mathrm{Out}_v}\in\{0,1,2\}$  for each~$v\in W$.
    By construction, exactly~$q_v$ demands corresponding to~$F$ leave~$v$, except when~$v=L_i$ with~$i\leq p$.
    In the latter case, we have~$q_v=1$ and no demand for~$F$ leaves~$L_i$.

    We now prove the correctness and start with the forward direction.
    So assume that~$\Phi$ is satisfiable and let~$\beta$ be a satisfying assignment.
    For each~$i \in [p]$, let~$\ell_i = x_i$ if~$\beta$ sets~$x_i$ to true and~$\ell_i = \neg x_i$, otherwise.
    We next construct a~$(2n-1)$-regular directed graph~$G=(V,A)$ such that setting each arc capacity to~$\nicefrac{1}{(2n-1)}$, $G$ can host~$\mathcal{M}$.
    Equivalently, setting each arc capacity to~$1$, $G$ can host~$(2n-1)\mathcal{M} = \mathcal{N}$.
    First, for each pair~$(u,v) \in V \times V$, we consider the integer part of~$a_{u,v}$ and add that many parallel arcs from~$u$ to~$v$ to~$A$.
    Next, for each~$(u,v) \in F$, we add one arc~$(u,v)$ to~$A$.
    Moreover for each~$i\in[p]$, we add one arc~$(L_i,\ell_i)$.
    Note that each vertex has in-degree and out-degree at most~$2n-1$ in~$G$.
    This holds both for auxiliary vertices and for vertices in~$W$ due to the definition of the demands to and from auxiliary vertices.
    If the out-degree of some vertex is less than~$2n-1$, then also the in-degree of some vertex is less than~$2n-1$ by the handshaking lemma.
    We can therefore arbitrarily add arcs to~$G$ until each vertex has in-degree and out-degree exactly~$2n-1$.
    This concludes the construction of~$G$.

    We next show that~$G$ (with all arcs having capacity~$1$) can host~$\mathcal{N}$.
    Every demand incident to an auxiliary vertex is an integer and can be satisfied via direct arcs.
    Every demand corresponding to a pair in~$F$ can also be hosted directly.
    For each~$i\in[p]$, route the demand~$\lambda$ from~$L_i$ to~$\ell_i$ directly and the demand~$\lambda$ to~$\neg \ell_i$ along~$(L_i,\ell_i)$ and~$(\ell_i, \neg \ell_i)$.
    For each clause~$C_j$, choose one true literal~$\ell^*_i\in C_j$.
    Route its demand~$\lambda$ from~$T_j$ up the in-tree to~$b^*$, down the out-tree to~$L_i$, and then through~$\ell^*_i$ and~$y_{\ell^*_i}$. From there, use either the arc~$(y_{\ell^*_i},c_j)$ if~$C_j$ contains two literals or if~$\ell^*_i$ is the third literal in~$C_j$ or the arcs~$(y_{\ell^*_i},d_j)$ and~$(d_j,c_j)$, otherwise.
    For~$i>m$, route the demand from~$T_i$ to~$L_i$ through both trees.
    
    We next show that no capacity constraints are violated.
    Each tree arc has residual capacity~$\nicefrac{1}{8}$ after routing its demand of~$\nicefrac{7}{8}$ directly.
    The~$k$ demands of value~$\lambda$ originating at the vertices~$T_i$ have total value~$k\lambda=\nicefrac{1}{8}$.
    Thus, the residual capacity of every tree arc suffices.
    Each arc~$(L_i,\ell_i)$ is used to route at most~$4\lambda \leq 1$ units in total.
    The arc~$(\ell_i,\neg \ell_i)$ routes~$1-\lambda+\lambda=1$ unit of demand.
    An arc~$(\ell,y_\ell)$ has residual capacity~$2\lambda$ and carries at most two demands of~$\lambda$ units each from some~$T_j$ to~$c_j$.
    Each arc~$(d_j,c_j)$ has residual capacity~$\lambda$ and carries at most one additional $\lambda$-unit demand from~$T_j$ to~$c_j$.
    Thus, no capacities are violated, and the constructed instance of \textsc{Demand-Aware Throughput} is a yes-instance.
    
    In the other direction, assume that a directed~$(2n-1)$-regular multigraph~$H$ with unit arc capacities can host~$\mathcal{N}$.
    Since there are no demands from a vertex to itself, we can assume without loss of generality that all demands are routed over simple paths.
    For a vertex~$v$, let~$\tau(v)$ be the total amount of flow whose paths contain~$v$ as an internal vertex.
    The flows originating at~$v$ and the flows passing through~$v$ share its outgoing capacity~$2n-1$, and the flow passing through~$v$ and ending at~$v$ share its incoming capacity.
    Hence, $\tau(v) \leq 2n-1 -\max\{\rho(v),\gamma(v)\}$.
    In particular, the sinks identified above cannot be internal vertices of any routing paths.
    The row and column sums computed above imply~$\tau(v)\leq \nicefrac{1}{4}$ for each~$v\in V$ and~$\tau(L_i)\leq \nicefrac{1}{8}$ for every~$i\in[p]$.
    Moreover, $\rho(v)>2n-2$ for every~$v\in W$.
    Hence, each of its~$2n-1$ outgoing arcs carries a positive amount of flow originating at~$v$.

    We first show that, for every~$v\in W$, the demand from~$v$ to~$\mathrm{Out}_v$ forces at least~$2n-1-q_v$ parallel arcs~$(v,\mathrm{Out}_v)$.
    To this end, consider the last arc~$(u,\mathrm{Out}_v)$ of a path for this demand.
    The vertex~$u$ cannot be an auxiliary vertex, because auxiliary vertices are sinks.
    If~$u\in W\setminus\{v\}$, then this arc must carry positive flow originating at~$u$.
    However, this is impossible as there is no demand from~$u$ to~$\mathrm{Out}_v$ and~$\mathrm{Out}_v$ is a sink.
    Thus, the demand is routed directly and requires at least~$2n-1-q_v$ parallel arcs.
    Thus, each vertex~$v \in W$ has at most~$q_v \leq 2$ arcs towards vertices other than~$\mathrm{Out}_v$.

    We next show that each~$(u,v)\in F$ is an arc in~$H$.
    Assume towards a contradiction that this is not the case for some~$(u,v) \in F$.
    Then, the~$\nicefrac{7}{8}$ units of flow from~$u$ to~$v$ have to pass through an internal vertex immediately after leaving~$u$.
    This second vertex cannot be~$\mathrm{Out}_u$, because this is a sink.
    As shown above, there are at most two other outgoing arcs to vertices~$w_1,w_2$ (with possibly~$w_1 = w_2$), and these vertices can forward at most~$\tau(w_i) \leq  \nicefrac{1}{4}$ units of flow, each.
    Together, they can therefore forward at most~$\nicefrac{1}{2}<\nicefrac{7}{8}$ units, a contradiction.
    Thus, each~$(u,v) \in F$ is an arc in~$H$ and as analyzed above, these arcs force all outgoing arcs for each~$u \in W$ except for a single arc at each vertex~$L_i$ with~$i \leq p$.

    We use this remaining arc to define a satisfying truth assignment for~$\Phi$.
    More specifically, let the outgoing arc for each~$L_i$ with~$i \leq p$ that is not forced by~$F$ or by integer demands in~$\mathcal{N}$ be~$(L_i,w_i)$.
    We next show that~$w_i\in\{x_i,\neg x_i\}$.
    Assume towards a contradiction that this is not the case.
    Note that~$w_i$ cannot be~$L_i$ or a sink as these cannot forward the two positive demands from~$L_i$ to~$x_i$ and to~$\neg x_i$.
    If~$w_i$ is an internal tree vertex (including~$b^*$), a vertex~$L_j$ with~$j\in[p]\setminus\{i\}$, a vertex~$y_{x_h}$ or~$y_{\neg x_h}$ for some~$h \in [p]$, or~$d_j$ for some~$j \in [m]$, then~$\gamma(w_i) \geq 2n-1-\nicefrac{1}{4}$.
    There is no demand from~$L_i$ to~$w_i$ for any of the above cases.
    Hence, any flow ending at~$w_i$ that uses~$(L_i,w_i)$ must pass through~$L_i$.
    The amount of flow is at most~$\tau(L_i)\leq \nicefrac{1}{8}$.
    The other~$2n-2$ incoming arcs of~$w_i$ can carry at most~$2n-2$ additional units ending there.
    This contradicts~$\gamma(w_i) \geq 2n-1-\nicefrac{1}{4} > 2n-2+\nicefrac{1}{8}$.
    Thus, $w_i \in \{x_j,\neg x_j\}$ for some~$j \in [p]$.
    Note that~$w_i$ then only has outgoing forced arcs to auxiliary vertices, to~$\neg w_i$, and to~$y_{w_i}$.
    These vertices can only forward to~$y_{\neg w_i}$ and to vertices~$d_j$ and~$c_j$ for clauses~$C_j$ that contain either~$w_i$ or~$\neg w_i$.
    Thus, the flow always stops in sinks without reaching~$x_i$ or~$\neg x_i$ unless~$w_i \in \{x_i,\neg x_i\}$.
    This shows that~$w_i \in \{x_i,\neg x_i\}$ for all~$i \leq p$.
    We construct an assignment~$\beta$ by setting~$x_i$ to true whenever~$w_i = x_i$ and to false otherwise.
    
    Lastly, it remains to show that~$\beta$ satisfies~$\Phi$.
    The demand~$1-\lambda$ from~$w_i$ to~$\neg w_i$ must use the direct arc between them as its other outgoing arcs cannot reach~$\neg w_i$ by the analysis above.
    The demand~$\lambda$ from~$L_i$ to~$\neg w_i$ must also use this arc.
    Hence, the arc~$(w_i,\neg w_i)$ is fully used and cannot carry any other demand.
    For each~$j\in[m]$, consider a positive-flow path for the demand from~$T_j$ to~$c_j$.
    The forced outgoing arcs imply that it first follows the in-tree to~$b^*$, then the out-tree to some~$L_i$ with~$i \leq p$, and then enters~$w_i$.
    From there, it cannot go towards~$\neg w_i$ as shown above, so it must continue through~$y_{w_i}$.
    The gadget for each clause then allows it to reach~$c_j$ only if~$w_i\in C_j$.
    Thus, every clause contains a literal that evaluates to true under~$\beta$, that is, $\beta$ satisfies~$\Phi$.
    This concludes the proof.
\end{proof}

\section{Conclusion}
We showed that computing the demand-aware throughput is NP-hard in two important scenarios. First, when the input matrix is doubly stochastic.
This resolves an open problem of Bentert, Avin, and Schmid~\cite{BAS26}.
Second, for doubly substochastic matrices, where every row and column contains at most three non-zero entries.
This is motivated by observations about the sparsity of real-world datacenter communication demands.
The latter result holds even without demands from a node to itself.

Our results leave several questions for further research.
First, we leave open the complexity for the case where each row and column in a doubly substochastic input matrix contains at most two non-zero entries.
Second, it would be interesting to investigate approximation algorithms for the demand-aware throughput, potentially building on matrix-rounding techniques developed in the context of reconfigurable datacenter networks~\cite{addanki2025vermilion}.

\smallskip

\noindent\textbf{Disclosure of Usage of generative AI.}
ChatGPT Pro 5.6 and 6.0 were used to discover~\cref{thm:doublystochastic} and to write a first draft of \cref{sec:doubly}.
Afterwards, the authors rewrote the section for human readers.
In the process, the proof was significantly simplified.
\Cref{thm:thesis} was established in the Bachelor's thesis of the first author and no form of generative AI was used in the process.
ChatGPT Pro 6.0 was lightly used to assist the writing procedure and to check the entire paper before submission.

\bibliographystyle{plainurl}
\bibliography{references}

\clearpage

\section*{Appendix: Missing proof details for \cref{prop:redblue}}

Here, we show that the constructed instance~$H$ of \textsc{Red-Blue Diamond Flow Partition} in the proof of \cref{prop:redblue} is a yes-instance if and only if the original instance~$(G,\phi,\mathcal{F})$ of \textsc{Multiset Triangle Coloring} is a yes-instance.

\begin{lemma}
    The reduction in the proof of \cref{prop:redblue} is correct.
\end{lemma}

\begin{proof}
    First assume that the original instance~$(G,\phi,\mathcal{F})$ of \textsc{Multiset Triangle Coloring} is a yes-instance and let~$\psi \colon \mathcal{F} \rightarrow [3]$ be a solution.
    We will show that one fifth of all arcs in the constructed graph~$H$ can be colored red such that the blue arcs can satisfy the red demands.
    For each~$t \in \mathcal{F}$, let~$v_t$ be the vertex in~$t$ such that~$\psi(t) = \phi(v_t)$.
    Note that such a vertex always exists and is unique since both~$\psi$ and~$\phi$ map to~$[3]$ and since~$\phi$ is a proper 3-coloring and therefore the three vertices in~$t$ get different colors from~$\phi$.
    For each~$t \in \mathcal{F}$, we color~$(u_t,v_t)$ red.
    All remaining arcs are colored blue.
    Since~$|\mathcal{F}|=|E|$ and~$|A| = 5|E|$, we colored exactly one fifth of all arcs red.
    It remains to show that all red demands can be satisfied.
    To this end, for each triangle~$t = \{v_t,x,y\} \in \mathcal{F}$, we use the arcs~$(u_t,x), (x,v_t), (u_t,y)$, and~$(y,v_t)$ to satisfy the 2-unit demand from~$u_t$ to~$v_t$.
    These use exactly the two blue outgoing arcs from~$u_t$.
    Moreover, for each edge~$\{u,v\}$, the two arcs~$(u,v)$ and~$(v,u)$ are used exactly once: both are used for triangles that include the edge~$\{u,v\}$.
    There exist exactly three such triangles in~$\mathcal{F}$ all with different colors.
    Hence, there are two different triangles~$t'$ and~$t''$ containing~$u$ and~$v$ such that~$\psi(t')=\phi(u) \neq \phi(v)=\psi(t'')$.
    The arc~$(u,v)$ is used for the demand from~$u_{t''}$ to~$v$ and the arc~$(v,u)$ is used for the demand from~$u_{t'}$ to~$u$.
    Thus, all demands are satisfied and no arc capacity is violated, that is, the constructed instance~$H$ of \textsc{Red-Blue Diamond Flow Partition} is a yes-instance.
    
    In the other direction, assume that~$H$ is a yes-instance and let~$R \subseteq A$ be a set of~$\nicefrac{|A|}{5}$ arcs that are colored red in a solution.
    We will show that~$(G,\phi,\mathcal{F})$ is a yes-instance of \textsc{Multiset Triangle Coloring}.
    We first show that~$R$ contains exactly one outgoing arc of~$u_t$.
    Assume towards a contradiction that~$R$ contains no outgoing arc of some vertex~$u_t$.
    Then, all three outgoing arcs are blue.
    However, $u_t$ has no incoming arcs and hence these arcs cannot be used to serve any demands, a contradiction to the fact that~$\nicefrac{4|A|}{5}$ blue arcs can satisfy~$\nicefrac{|A|}{5}$ 2-unit demands.
    If~$R$ contains more than one outgoing arc of some~$u_t$, then the demand of at least~$4$ cannot be satisfied as there is at most one arc with a capacity of one leaving~$u_t$.
    Since~$|\mathcal{F}|=\nicefrac{|A|}{5}$, this shows that exactly one outgoing arc of each~$u_t$ is red and all other arcs are blue.
    For each triangle~$t \in \mathcal{F}$, let~$w_t$ be the vertex such that~$(u_t,w_t) \in R$.
    We set~$\psi(t) = \phi(w_t)$.
    Lastly, we show that~$\psi$ is a solution to the initial instance~$(G,\phi,\mathcal{F})$ of \textsc{Multiset Triangle Coloring}.
    Note that for a triangle~$t = \{w_t,x,y\}$, the only way to satisfy the 2-unit demand from~$u_t$ to~$w_t$ via paths of length~$2$ is to fully use the arcs~$(u_t,x), (x,w_t), (u_t,y)$, and~$(y,w_t)$.
    Hence, each arc~$(u,v)$ where~$u \neq u_t$ for any~$t \in \mathcal{F}$ is only used for demands towards~$v$.
    Since all blue arcs are used fully, it holds for each edge~$\{u,v\} \in E$ that there is demand towards~$u$ and demand towards~$v$ in the solution.
    Now, assume towards a contradiction that there exists an edge~$\{u,v\} \in E$ such that two triangles~$t$ and~$t'$ both contain both~$u$ and~$v$ and~$\psi(t) = \psi(t')$.
    If~$\psi(t) = \phi(u)$, then the arc~$(v,u)$ is used twice, a contradiction.
    The same holds for~$\psi(t) = \phi(v)$.
    If~$\psi(t) \notin \{\phi(u),\phi(v)\}$, then there is a third triangle~$t''$ that contains both~$u$ and~$v$.
    It holds that~$\psi(t'') \neq \phi(u)$ or~$\psi(t'')\neq \phi(v)$.
    In the former case, the capacity of the arc~$(v,u)$ is not used for paths of length~$2$ and in the latter, the arc~$(u,v)$ is not used in this way.
    Both contradict that~$R$ is a solution.
    Hence, for each edge, it holds that all three triangles containing the edge receive different colors by~$\psi$, that is, $\psi$ is a solution.
\end{proof}

\end{document}